\documentclass[a4wide,11pt]{article}

\pdfoutput=1 

\usepackage[table]{xcolor}
\usepackage{colortbl}
\RequirePackage{ifpdf} 
\usepackage{amsmath,amsfonts} 
\usepackage{mathtools}
\usepackage{cases}
\usepackage[T1]{fontenc}
\usepackage{upquote,multirow,slashed}
\usepackage{authblk}
\usepackage[nobreak]{cite}
\usepackage{appendix}
\usepackage{empheq}
\usepackage{lipsum}
\usepackage{wasysym}

\usepackage{jheppub}

\usepackage{pstricks}
\usepackage[final]{pdfpages} 
\usepackage{ifpdf} 
\usepackage{slashed}
\usepackage[normalem]{ulem}
\usepackage{color}
\usepackage{xcolor}
\definecolor{urlblue}{rgb}{0.2,0.4,0.7}
\definecolor{citegreen}{rgb}{0,0.6,0.2}
\definecolor{linkred}{rgb}{0.9,0.2,0.1}
\usepackage{hyperref}
\hypersetup{colorlinks=true, citecolor=citegreen, linkcolor=blue, urlcolor=blue}

\usepackage{graphics}
\usepackage{etoolbox} 
\usepackage{fixmath}
\usepackage{psfrag}
\usepackage{autobreak}
\usepackage{marginnote}
\usepackage{scalerel}
\usepackage{enumitem}
\usepackage{appendix}
\usepackage{caption} 
\usepackage{todonotes}
\usepackage{notoccite} 

\AtBeginDocument{%
  \binoppenalty=10000\relax
  \relpenalty=10000\relax
  \emergencystretch=3em\relax
}

\newcommand{\NOdisplay}[1]{ }
\newcommand{\Oals}[1]{\mathcal{O}(\alpha_s^{#1})}

\def\MSbar{\overline{\mathrm{MS}}}

\def\HtoBBX{H \rightarrow b\bar{b} + X}
\def\HtoBBx{H \rightarrow b\bar{b} + X_{\text{light}}}
\def\HtoBBBBx{H \rightarrow b\bar{b} b\bar{b} + X_{\text{light}}}
\def\ggZH{gg \rightarrow ZH}
\def\ggZHs{gg \rightarrow Z^{*}H}

\title{
Higgs decays to $b$-quarks through $\mathcal{O}(\alpha_s^4)$ and $b$-mass effects
}

\author[a]{Long Chen,}
\emailAdd{longchen@sdu.edu.cn}

\author[b]{Xiang Chen,}
\emailAdd{xiang.chen@physik.uzh.ch}

\author[c]{Xin Guan,}
\emailAdd{xinguan2@stanford.edu}

\author[b]{Marco Niggetiedt}
\emailAdd{marco.niggetiedt@physik.uzh.ch}

\affiliation[a]{School of Physics, Shandong University, Jinan, Shandong 250100, China}
\affiliation[b]{Physik-Institut, Universit\"at Z\"urich, Winterthurerstrasse 190, CH-8057 Z\"urich, Switzerland}
\affiliation[c]{SLAC National Accelerator Laboratory, Stanford University, Stanford, California 94039, USA}

\abstract{
We report on the perturbative QCD corrections to $H \rightarrow b\bar{b} + X$ with massive $b$-quarks through $\mathcal{O}(\alpha_s^4)$ in the large-mass approximation of $t$-quark loop effects, including the first determination of the $y_b y_t$ contribution at this order. 
The QCD scale uncertainty is reduced to about $\pm 0.25 \%$, comparable to the projected experimental precision on the $b\bar b$ signal rate at future lepton colliders.  
The leading $b$-mass-suppressed double-logarithmic corrections in the $y_b\,y_t$-part (including both virtual and real-radiation corrections) are extracted, and we find that, at the next-to-next-to-leading order examined here, only the Abelian components remain the same as predicted by the known factorization formula for the IR-subtracted Higgs-gluon form factor. 
Using the low-energy Higgs theorem and a peculiar \textit{invariance} property we noted for this class of terms, we propose a conjecture for the all-order structure of the leading quark-mass-suppressed double-logarithmic QCD corrections to $gg \rightarrow Z^{*}H$ with an off-shell Z-boson and (soft) Higgs. 
Lastly, we demonstrate how to compute $\overline{\Gamma}_{b\bar{b}X}$ \textit{directly} from squared amplitudes defined with an $\overline{\mathrm{MS}}$ mass from the outset; 
this computation, together with the quark mass-scheme transformation formula, exposes non-trivial implications concerning the systematic cancellation of the intermediate infrared power divergences generated by repeated derivatives of self-energy functions, as well as the order-by-order cancellation of the ill-defined distribution terms that arise when a \textit{non-pole} mass is employed throughout.
}

\begin{document}
\preprint{ZU-TH 52/26, SLAC-PUB-261130}

\allowdisplaybreaks[4]
\unitlength1cm
\maketitle
\flushbottom

\section{Introduction}
\label{sec:intro}

Within the Standard Model (SM), the Higgs field is introduced to give masses to the electroweak gauge bosons, quarks and leptons, virtually all massive fundamental particles of the SM, including the Higgs boson itself, in a way compatible with perturbative \textit{renormalizability}.
Its mass has been measured to be around 125.1~GeV~\cite{ParticleDataGroup:2026mpi} 
and its predicted SM total decay width is about 4.1~MeV~\cite{LHCHiggsCrossSectionWorkingGroup:2016ypw} 
which is, however, too small to be \textit{directly} observable at the Large Hadron Collider.   
The state-of-the-art result for the perturbative QCD corrections to the total \textit{hadronic} decay width of the Higgs boson is at $\Oals{4}$, reported in ref.~\cite{Davies:2017xsp} extending and completing earlier work~\cite{Chetyrkin:1997vj,Baikov:2005rw,Baikov:2006ch}, in five-flavor massless QCD augmented by the effective Higgs--gluon (and Higgs--$b$-quark) interactions induced by integrating out the heavy top-quark fields~\cite{Shifman:1979eb,Vainshtein:1980ea,Inami:1982xt,Kniehl:1994ju,Chetyrkin:1996wr,Chetyrkin:1996ke,Chetyrkin:1997un,Chetyrkin:2025qpc}.
This was achieved using the optical theorem by taking the absorptive or imaginary part of the bi-operator correlators between the scalar-current operators --- generated by the $b$-quark Yukawa coupling $y_b$ --- and/or the effective Higgs--gluon operators (characterized by the $t$-quark Yukawa-coupling $y_t$); 
in particular, the contribution from the dominant decay channels into $b$-quark pairs via the $b$-quark Yukawa interactions --- with a branching ratio of more than 50\%~\cite{LHCHiggsCrossSectionWorkingGroup:2016ypw} --- was determined by taking the imaginary part of the two-point scalar-current correlator at the five-loop order~\cite{Baikov:2005rw} in massless QCD.

In the limit in which all active quark flavors, including the $b$-quark, are taken to be massless, the decay channels with $b$-quarks cannot be fully separated from those without $b$-quarks, either experimentally or theoretically, as it is well known that the number and flavor of massless quarks are not themselves infrared-safe observables at high orders due to collinear divergences. 
An infrared-safe, finite grouping of the perturbative QCD corrections to the total hadronic decay width in this limit can be made essentially according to whether there is an overall quadratic $b$-quark mass dependence, rather than according to the partonic final states (we refer to ref.~\cite{Davies:2017xsp} for more details).  
With a finite $b$-quark mass, such a separation becomes feasible, including the separation of $\HtoBBx$ from $\HtoBBBBx$, etc., where $X_{\text{light}}$ denotes light QCD partons without massive $b$-quarks, at least theoretically from the viewpoint of infrared finiteness.  
One can then talk about the perturbative corrections to the decay channels of the Higgs boson containing a pair of massive $b$-quarks, i.e.~$\HtoBBX$.  
The full quark-mass effects in Higgs decays to $b$-quarks at one-loop order have been
known for a long time~\cite{Braaten:1980yq}, and have been computed through $\mathcal{O}(\alpha_s^2)$ at the inclusive level~\cite{Chetyrkin:1997mb,Harlander:1997xa,Chetyrkin:1998ix,Schreck:2007um,Primo:2018zby,Wang:2023xud} and at the fully differential level~\cite{Bernreuther:2018ynm}. 
We refer to refs.~\cite{Chetyrkin:1996ke,Djouadi:1997yw,deFlorian:2016spz,Spira:2016ztx} for reviews of further perturbative corrections, including top-quark-mass-suppressed terms and electroweak effects. 
Partial results for bottom mass effects beyond $\Oals{2}$ have also been presented, for the $y_b\, y_t$-dependent contribution through $\Oals{3}$~\cite{Mondini:2020uyy,Wang:2024ilc} and, more recently, for the $y_t\, y_t$-dependent contribution up to $\Oals{4}$~\cite{Wang:2026zfy} which starts at $\Oals{3}$.

The experimental prospects for $\HtoBBX$ provide a benchmark for the precision required of these QCD predictions.
In 2018, ATLAS and CMS observed this decay in combined analyses dominated by associated $VH$ production, reporting signal strengths of approximately $1.01\pm0.20$ and $1.04\pm0.20$, respectively~\cite{Aaboud:2018zhk,Sirunyan:2018kst}.
At the HL-LHC, a coupling fit assuming $3\,\mathrm{ab}^{-1}$ projects a relative uncertainty of $3.6\%$ on the bottom Yukawa coupling modifier $\kappa_b$~\cite{deBlas:2019rxi}.
For the $250$~GeV ILC programme with a total integrated luminosity of $2\,\mathrm{ab}^{-1}$, the projected relative uncertainty on $\sigma_{ZH}\times\mathrm{BR}(H\rightarrow b\bar{b})$ is $0.72\%$ for each of the two main beam polarization configurations~\cite{deBlas:2019rxi}.
For the same observable, the FCC-ee design study projects a statistical uncertainty of $0.30\%$ at $240$~GeV with $5\,\mathrm{ab}^{-1}$~\cite{FCC:2018evy}.
A CEPC study at $240$~GeV projects a statistical uncertainty of $0.27\%$ on the $H\rightarrow b\bar{b}$ signal strength with $5.6\,\mathrm{ab}^{-1}$, falling to $0.14\%$ when extrapolated to $20\,\mathrm{ab}^{-1}$~\cite{Zhu:2022lzv}.
To illustrate the implications for theory, consider a determination of the squared bottom Yukawa coupling $\lvert y_b\rvert^2$ with a relative experimental uncertainty of $0.5\%$.
Since the tree-level partial width is proportional to the squared coupling, this precision corresponds to an uncertainty of about $0.010$~MeV for a reference width of $2$~MeV.
To keep the perturbative QCD uncertainty subdominant, we take one third of this value, or about $0.003$~MeV, as a target for the uncertainty in the partial width $\Gamma_{b\bar{b}X}$.
~\\

In the present work, we are concerned with the high-order perturbative QCD corrections to the process of Higgs decay to massive $b$-quarks, $H \rightarrow b\bar{b} + X$, where only the Yukawa couplings for the $b$-quark and the $t$-quark are kept non-zero but the $t$-quark-loop contributions are treated in the heavy-top limit using an effective Lagrangian~\cite{Shifman:1979eb,Inami:1982xt,Kniehl:1994ju,Chetyrkin:1996wr,Chetyrkin:1996ke,Chetyrkin:1997un,Gerlach:2018hen,Chetyrkin:2025qpc}. 
In addition to advancing the precision frontier of fixed-order perturbative calculations for $H \rightarrow b\bar{b} + X$, 
we have investigated the structure of the leading $b$-mass logarithms in the  $y_b\, y_t$-contribution, which captures the dominant finite bottom-mass effects in the $y_b$-dependent contributions to these decays. 
We find that, at the next-to-next-to-leading perturbative order examined here, only the Abelian components of the leading $b$-mass-suppressed double-logarithmic corrections, including both virtual and real-radiation corrections, remain the same as those predicted by the known factorization formula for the IR-subtracted on-shell Higgs-gluon form factor~\cite{Liu:2017vkm}. 
Lastly, using the inclusive decay width of $\HtoBBx$ as a prototype example, we illustrate how the perturbative corrections to a physical observable in a heavy-quark production process can be computed without making any reference to the pole mass of heavy quarks, both conceptually and technically; 
we comment on the appearance and cancellation of the intermediate infrared power divergences and the ill-defined distribution terms (in the presence of absorptive parts in the self-energy functions) when a \textit{non-pole} mass, e.g.~$\MSbar$-mass or $\sigma$-mass~\cite{Chen:2025iul,Chen:2025zfa}, is employed from the outset.

\section{Perturbative corrections through $\mathcal{O}(\alpha_s^4)$ in HEFT}

To facilitate the study of the finite $b$-quark mass effects in perturbative QCD corrections to the inclusive decay rate of $\HtoBBX$ through $\mathcal{O}(\alpha_s^4)$, we take advantage of the well-known fact that the $t$-quark loop effects for on-shell Higgs production and decay can be well approximated\footnote{Power corrections $\sim 1/m_t^2$ to $\HtoBBX$ are $\lesssim 1\permil$ and known~\cite{Chetyrkin:1995pd,Larin:1995sq,Schreck:2007um}} by an effective field theory where the $t$-quark is integrated out in the heavy-top limit. 
The effective Lagrangian of the resulting heavy-top Higgs effective field theory (HEFT)~\cite{Shifman:1979eb,Inami:1982xt,Kniehl:1994ju,Chetyrkin:1996wr,Chetyrkin:1996ke,Chetyrkin:1997un,Gerlach:2018hen,Chetyrkin:2025qpc} can be written as  
\begin{equation}
\mathcal{L}_{\rm HEFT} = 
\mathcal{L}_{\rm QCD}^{(5)}  
\,-\,\frac{H}{v}
\big( C_1 [G_{\mu\nu}^a\, G^{a\,\mu\nu}]_R 
+ C_2 [m_b \bar{\psi}_b\, \psi_b ]_R \big)
\label{eq:Lagrangian}
\end{equation}
where $\mathcal{L}_{\rm QCD}^{(5)}$ denotes the usual five-flavor QCD Lagrangian (with a massive $b$-quark), and $C_1$ and $C_2$ are the renormalized Wilson coefficients of the renormalized effective Higgs-gluon operator and the $b$-quark Yukawa interaction which are known to higher orders in $\alpha_s$~\cite{Kramer:1996iq,Kataev:1981gr,Chetyrkin:1997un,Schroder:2005hy,Chetyrkin:2005ia,Liu:2015fxa,Gerlach:2018hen,Chetyrkin:2025qpc}. 
The renormalization of the two effective local operators in~\eqref{eq:Lagrangian} is well known, and we refrain from repeating it here but kindly refer to, e.g.~refs.~\cite{Gerlach:2018hen,Chetyrkin:2025qpc}, for detailed discussions.   
In particular, the renormalization of the QCD corrections to the $b$-quark Yukawa coupling $y_b$ can be made completely independent of that for the $b$-quark propagator mass, although their renormalization constants share the same $\MSbar$ factor.

The decay rate of $\HtoBBX$ computed using $\mathcal{L}_{\rm HEFT}$~\eqref{eq:Lagrangian} may be written as 
\begin{equation} \label{eq:width-decomposition}
\Gamma_{b\bar{b}X} \equiv
C_2^2\,\Gamma_{b\bar{b}X}^{bb} + C_1 C_2\,\Gamma_{b\bar{b}X}^{bt} + C_1^2\,\Gamma_{b\bar{b}X}^{tt}\, 
\end{equation}
where the labels $bb,bt,tt$ refer to the three operator products and are related to $b/t$-quark Yukawa couplings $y_{b/t}$ to provide a physically transparent organization of the QCD corrections.  
With this setting, our results to be presented below can then be conveniently stated as the perturbative QCD corrections to $H \rightarrow b\bar{b} + X$ with finite $b$-quark-mass effects computed in HEFT, 
up to four-loop integrals with on-shell cuts through at least one pair of massive $b$-quarks.
To be specific, this covers the perturbative QCD corrections through $\Oals{3}$ for the $y_b^2$-part (partially evaluated with full mass dependence), $\Oals{4}$ for the $y_b\,y_t$-part and $\Oals{5}$ for the $y_t^2$-part. 
Incorporating the known $\Oals{4}$ correction for the $y_b^2$-part~\cite{Baikov:2005rw} without the tiny $b$-quark-mass effects --- estimated to be about $\mathcal{O}(\alpha_s^4\, m_b^2/m_h^2) < 10^{-6}$ relative to the leading result --- our work virtually completes, as far as practical phenomenology is concerned, the perturbative QCD corrections to Higgs decays to massive $b$-quarks through $\mathcal{O}(\alpha_s^4)$.

Our main focus in this work is the four-loop contribution to $\Gamma_{b\bar{b}X}^{bt}$ contributing at $\mathcal{O}(\alpha_s^4)$, which actually encodes the dominant \textit{finite} $b$-quark mass effects (with the $b$-quark Yukawa coupling in the $\MSbar$ scheme).  
For completeness, the same computational setup also provides the four-loop contributions to $\Gamma_{b\bar{b}X}^{bb}$ and $\Gamma_{b\bar{b}X}^{tt}$.  
These correspond to $\mathcal{O}(\alpha_s^3)$ and $\mathcal{O}(\alpha_s^5)$, respectively. 
Throughout the calculation the bottom-quark mass is retained exactly.
We work in dimensional regularization with $d=4-2\epsilon$.

\subsection{Computational setup}
\label{sec:computation}

\paragraph{Cut integrals and integral reduction}
\label{subsec:cuts-reduction}

Instead of obtaining the inclusive rate from the imaginary part of the
complete forward-scattering amplitude, we evaluate its individual cuts
separately. This allows us to distinguish contributions with different
final-state multiplicities and simplifies the IBP reduction and the
subsequent differential equations, since many sectors are trivially absent
for a given cut. The determination of the boundary values, however, is
more involved.

The Feynman diagrams were generated with \texttt{DiaGen}~\cite{Czakon:2026cfu},
and the cut diagrams and integral families were organized with
\texttt{CalcLoop}\footnote{Y.-Q.~Ma, \texttt{CalcLoop}, \url{https://gitlab.com/multiloop-pku/calcloop}.}. Most IBP reductions were performed with
\texttt{Kira}~\cite{Maierhofer:2017gsa,Klappert:2020nbg,Lange:2025fba}, using
\texttt{FireFly}~\cite{Klappert:2019emp,Klappert:2020aqs} for finite-field
reconstruction. For a subset of topologies containing loop subgraphs on both sides of
the cut we instead employed \texttt{Blade}~\cite{Guan:2024byi} in combination
with \texttt{FiniteFlow}~\cite{Peraro:2019svx}.
For the $C_1C_2$ and $C_1^2$ contributions together, the triple-real (RRR),
double-virtual--real (VVR), virtual--double-real (VRR) and triple-virtual
(VVV) contributions require 1108, 1329, 2038 and 578 master integrals,
respectively.

Before the complete reduction, we optimize the master-integral basis by
testing candidate integrals at fixed numerical values of the kinematic
variables. We reduce the degrees of the rational coefficients in the
differential equations and, where possible, simplify the dependence of
their denominators on $d$. For example, in one non-planar VRR family the maximal residual
numerator and denominator degrees decrease from 98 and 27 to 49 and zero,
respectively, reducing the number of finite-field probes from 17341 to
4656. These degrees are measured after \texttt{FireFly} has reconstructed
the univariate factors, so a vanishing residual denominator degree means
that no further denominator reconstruction is required, not that physical
singularities are absent.

\paragraph{Differential equations and boundary values}
\label{subsec:de-boundary}

For the vector of master integrals $\vec I(z,\epsilon)$, with
$z = m_b^2/m_H^2$, we derive a first-order system of differential equations,
\begin{equation}
  \frac{\mathrm{d}}{\mathrm{d}z}\vec I(z,\epsilon)
  =
  A(z,\epsilon)\,\vec I(z,\epsilon)\,.
  \label{eq:z-de}
\end{equation}
The boundary values are determined at $z_0 = 1/687$, approximately the
physical value of $(m_b/m_H)^2$, using a substantially modified
implementation of the auxiliary-mass-flow method of
\texttt{AMFlow}~\cite{Liu:2022chg,Huang:2026rjb}.
For the uncut forward-scattering amplitude, the shift
$m_b^2 \longrightarrow m_b^2+i\eta$ can be applied uniformly to all massive
propagators, amounting to a shift of the common mass parameter. Here $\eta<0$ gives the Feynman prescription for a denominator $p^2-m_b^2+i0$, and the deformation is conjugated on the other side of a cut.
For cut integrals, only the uncut massive propagators can be
shifted, so $\eta$ introduces an independent mass parameter, increasing
the number of master integrals and complicating the singularity structure.
The resulting system,
\begin{equation}
  \frac{\mathrm{d}}{\mathrm{d}\eta}\vec I(\eta,\epsilon)
  =
  M(\eta,\epsilon)\,\vec I(\eta,\epsilon)\,,
  \label{eq:eta-de}
\end{equation}
is solved from boundary conditions at large $\eta$ towards $\eta=0$.
Since the differential equations in $\eta$ are considerably more complicated
than those in $z$, it would have been more efficient to perform the
auxiliary-mass-flow computation at a regular value of $z$ farther from the
massless limit and then evolve to $z_0$ using~\eqref{eq:z-de}.

For some integral families, we lowered the Poincar\'e rank of problematic
blocks by changing the master-integral basis by hand, following the strategy
of ref.~\cite{Lee:2014ioa}, to enable matching at the singular point $\eta=0$.
For the $H\to b\bar b b\bar b+X$ contribution, we instead used local
Frobenius solutions to match the regular auxiliary-mass-flow solutions to
the singular point $\eta=0$, avoiding complete manual Fuchsification.

\paragraph{Treatment of the dimensional regulator}
\label{subsec:epsilon-fit}

A further simplification is obtained by carrying out the reductions and
the numerical evaluation of the master integrals at fixed values of
$\epsilon$.  In this way $\epsilon$ is removed as an algebraic variable
from the most demanding stages of the calculation.  This considerably
simplifies the finite-field reconstruction, improves the numerical
stability, and allows the different $\epsilon$ samples to be evaluated
independently.

For each required quantity we use ten fixed values of $\epsilon$.
The dependence on the dimensional regulator is restored only after the
master integrals have been combined into the corresponding bare
amplitudes.  Since the pole structure is known to be of Laurent type,
we fit the numerical samples to the ansatz
\begin{equation}
  {\cal A}(\epsilon,z)
  =
  \sum_{k=k_{\rm min}}^{k_{\rm max}}
  \epsilon^k\,{\cal A}^{(k)}(z)\,.
  \label{eq:epsilon-fit}
\end{equation}
This procedure avoids the propagation of explicit Laurent series through
the IBP reduction and through the numerical solution of the differential
equations.

The boundary integrals were evaluated independently a second time with
doubled numerical precision. At fixed values of $\epsilon$ the two
evaluations agree to more than 50 decimal digits. The considerably
smaller final accuracy is dominated by numerical cancellations and by
the reconstruction of the $\epsilon$ dependence. Varying the details
of the $\epsilon$ fit indicates that approximately ten digits are
reliable for the finite parts of the bare amplitudes. After
renormalization, the cancellation of the remaining $\epsilon$ poles
provides an additional precision test.

\paragraph{Evolution in the bottom-quark mass and massless expansion}
\label{subsec:z-evolution}

Starting from the numerical boundary values at $z_0$, the master
integrals are evolved with the differential equations~\eqref{eq:z-de}.  We employ the differential-equation solver contained
in our modified version of \texttt{AMFlow}.  Local series solutions are
generated to order 600 both for the numerical evolution between
successive points and for the matching to the expansion about $z=0$.
The high expansion order is particularly useful because the physical
boundary point $z_0$ lies rather close to the singular point at
the origin.

Close to the massless limit the solutions take the generic form
\begin{equation}
  I_i(z,\epsilon)
  =
  \sum_{n}
  \sum_{p}
  c_{i,n,p}(\epsilon)\,
  z^{\,n}\log^p z\,,
  \label{eq:z-expansion-generic}
\end{equation}
with the set of powers determined by the local differential system. At fixed $\epsilon$ the exponents $n$ may include $\epsilon$-dependent shifts, which generate further logarithms upon expansion in $\epsilon$.
The $\epsilon$ dependence of the coefficients is reconstructed only
after the master integrals have been assembled into the amplitudes, in
the same way as described in the paragraph on the treatment of the
dimensional regulator.  
At $\mathcal{O}(\alpha_s^4)$ the bare $C_1C_2$ contribution contains
logarithms up to $\log^6 z$ in its $\epsilon^0$ coefficient.  We have generated the corresponding
small-$z$ expansions for all contributions considered in this work.

\subsection{Numerical results}
\label{sec:n3lores}

For our numerical benchmark, we use five-flavor perturbative QCD with the $\MSbar$ $b$-quark mass $\overline{m}_b(\mu=\overline{m}_b) = 4.18$~GeV~\cite{ParticleDataGroup:2024cfk} and the five-flavor $\MSbar$-renormalized QCD coupling $\alpha_s^{(5)}(m_z) = 0.1179$ (with four-loop running to other scales of interest). 
We thus obtain $\overline{m}_b(m_h) = 2.79$~GeV with $m_h =125.13$~GeV from the PDG, together with $\alpha_s^{(5)}(m_h) = 0.11253$, and the on-shell or pole mass $m^{os}_b = 4.92$~GeV from $\overline{m}_b(\overline{m}_b) = 4.18$~GeV using the three-loop conversion factor. 
The remaining four light quark flavors are all taken to be massless, and the effects of the top quark are encoded via the effective Wilson coefficients at leading power in $1/m_t$, which are taken from refs.~\cite{Chetyrkin:1997un,Schroder:2005hy,Chetyrkin:2005ia,Liu:2015fxa,Gerlach:2018hen}.\footnote{Further corrections to the effective Lagrangian of HEFT in use that are suppressed by the inverse top quark mass are known to be very small~\cite{Chetyrkin:1995pd,Larin:1995sq,Schreck:2007um}, leading to a shift in the decay width of $\HtoBBX$ of less than $0.001$~MeV (with typical Standard Model parameter settings). These small corrections are thus not included in the present discussion. 
}  
For the numerical evaluation below, we take the $t$-quark pole mass value $m_t^{os} = 172.6$~GeV identifying it for this benchmark with the PDG direct-reconstruction average~\cite{ParticleDataGroup:2026mpi}. 
In view of the well-known discussion of the appearance of the non-power-suppressed logarithmic dependence on $m_b^2/m_h^2$ in the fixed-order perturbative result for $\HtoBBX$ with the $b$-quark Yukawa coupling defined in the on-shell scheme~\cite{Vainshtein:1980ea,Braaten:1980yq,Inami:1982xt,Kniehl:1994ju}, see the subsection~\ref{subsec:H2bbggsLLD} for more comments, we present below our best theoretical prediction for the QCD corrections to $\HtoBBX$ using the $\MSbar$-renormalized $b$-quark Yukawa coupling.
At the usual choice of renormalization scale $\mu = m_h$, our final result for the decay width of $\HtoBBX$ defined in~\eqref{eq:width-decomposition} derived using the above benchmark setting reads 
\begin{equation}\label{eq:totalres}
\overline{\Gamma}_{b\bar{b}X}(\mu=m_h) =  2.3760_{bb} + 0.0389_{bt} + 0.0177_{tt}  = 2.4326(60) ~\text{MeV}\,.
\end{equation} 
The number in parentheses at the end indicates the usual residual QCD-scale uncertainty derived by averaging the absolute shifts at the endpoints obtained by varying the renormalization scale $\mu$ from $m_h/2$ to $2\, m_h$, which is about $\pm 2.5 \permil$. 
Contributions from the perturbative Wilson coefficients in~\eqref{eq:width-decomposition} are included up to the perturbative order in question. 
Here is the breakdown of eq.~\eqref{eq:totalres} according to the perturbative orders (coefficients in MeV):  
\begin{align}\label{eq:totalres_breakdown}
\overline{\Gamma}_{b\bar{b}X}(\mu=m_h) 
&= 
1.9121_{bb}
\,+\,
\alpha_s\, 3.4471_{bb}\,
\,+\, \alpha_s^2\, \big( 5.8119_{bb} \,+\, 1.4424_{bt} \big) \nonumber\\
& \,+\, \alpha_s^3\, \big( 3.379_{bb}\,+\, 9.9741_{bt}\,+\, 6.3214_{tt} \big)  \nonumber\\
& \,+\, \alpha_s^4\, \big( -15.24_{bb}\,+\, 40.024_{bt}\,+\, 54.158_{tt} \big) 
\end{align}
The numbers in eq.~\eqref{eq:totalres} can be reproduced by inserting $\alpha_s^{(5)}(m_h) = 0.11253$. 
The $\MSbar$ result for the $y_b y_b$-component exhibits excellent perturbative convergence, with the $\mathcal{O}(\alpha_s^3)$ and $\mathcal{O}(\alpha_s^4)$ corrections contributing, respectively, about $0.005$~MeV and $-0.002$~MeV, already at the level of the per-mille precision goal for $\HtoBBX$ in the Introduction.
The massless scalar-correlator inputs to the $\mathcal{O}(\alpha_s^3)$ and $\mathcal{O}(\alpha_s^4)$ coefficients of the $\MSbar$ result for the $y_b y_b$-component in eq.~\eqref{eq:totalres_breakdown} are taken from ref.~\cite{Baikov:2005rw}, which provides an excellent approximation of the fully massive result in this scheme, sufficiently accurate for the present analysis, due to the absence of non-power-suppressed logarithms in the small ratio $\bar{m}^2_b/m^2_h \sim \mathcal{O}(0.001)$.  
It is thus clear that up to $\mathcal{O}(\alpha_s^4)$, the $y_by_t$-component and $y_ty_t$-component of the $bb$-channel are both quite significant. 
More specifically, the individual $y_by_t$- and $y_ty_t$-contributions at $\mathcal{O}(\alpha_s^3)$ and $\mathcal{O}(\alpha_s^4)$ are about $0.01$~MeV, more than twice as large as the respective $\MSbar$-renormalized $y_by_b$-component.
If one had taken a strictly massless $b$-quark propagator, the $y_by_t$-component would have been exactly zero. 
The numbers in eq.~\eqref{eq:totalres_breakdown} show that this piece encodes the dominant finite $b$-quark mass effect for $\HtoBBX$, whose incorporation is crucial for reliably extracting the partial decay width of the Higgs boson into massive $b$-quarks with sub-percent or per-mille accuracy.

The perturbative convergence exhibited in the $y_by_t$-component is not as good as in the $y_by_b$-component, and is even worse in the $y_ty_t$-component, and there is virtually no improvement by taking $\MSbar$ renormalization for the $b$-quark Yukawa coupling (cf.~eq.~\eqref{eq:totalres_breakdown_OS}) with the chosen input parameters. 
This is because the dominant (double) logarithmic terms in the $y_by_t$-component 
are not eliminated or even changed by changing the $b$-quark Yukawa-coupling (and mass) renormalization schemes. (See Section~\ref{sec:masslogs} for further discussion.)  
On the other hand, there is a cancellation of these kinds of logarithmic dependence 
between the $b\bar{b}X$-cuts and $ggX$-cuts~\cite{Chetyrkin:1995pd} as expected based on the Kinoshita–Lee–Nauenberg theorem or the finiteness of the hadronic Higgs decay width explicitly verified up to $\mathcal{O}(\alpha_s^4)$~\cite{Davies:2017xsp}, especially so in the high-energy or small $b$-quark mass limit where neither is separately IR finite. 
Consequently, the perturbative convergence for the $y_by_t$-component in the total hadronic Higgs decay width becomes much better, as demonstrated explicitly~\cite{Davies:2017xsp} in the leading $m_b$-power approximation (applicable only to the total inclusive decay width as the decay final states with or without $b$-quarks can no longer be separated due to individual intermediate divergences of IR origin). 
We have explicitly computed the QCD corrections to the $y_by_t$-component for $H \rightarrow gg +X_{\rm light}$ up to $\mathcal{O}(\alpha_s^4)$, and explicitly verified this cancellation in section~\ref{sec:masslogs}.

We note that the perturbative correction to the $y_ty_t$-component starts at $\mathcal{O}(\alpha_s^3)$, and the perturbative coefficients in the $y_ty_t$-component grow rapidly in~\eqref{eq:totalres_breakdown}.   
In fact, we have also explicitly computed the $\mathcal{O}(\alpha_s^5)$ correction to the $y_ty_t$-component with a massive $b$-quark, and its size is about half that of the $\mathcal{O}(\alpha_s^4)$ correction in this category listed in~\eqref{eq:totalres_breakdown} at $\mu=m_h$, indicating slow convergence. 
This slow convergence can also be understood in terms of logarithmic enhancements of IR origin, some of which are not power-suppressed in $m_b$. These enhancements are unrelated to and hence not removed by the change of the $b$-quark Yukawa or mass renormalization from the on-shell scheme to the $\MSbar$ scheme~\cite{Ghira:2023bxr}, since after all in the limit of a massless $b$-quark $\HtoBBX$ cannot be physically fully distinguished from the decay final states consisting of only gluons and other light quarks. 
This partial $\mathcal{O}(\alpha_s^5)$ correction is not included in the present numerical analysis, but the aforementioned information motivates a resummation-improved treatment.

When using on-shell Yukawa-coupling renormalization with the on-shell or pole mass $m^{os}_b = 4.92$~GeV, we obtain a decay width of $2.521$~MeV at the renormalization scale $\mu = m_h$ whose perturbative breakdown (coefficients in MeV) reads: 
\begin{align}\label{eq:totalres_breakdown_OS}
\Gamma^{os}_{b\bar{b}X}(\mu=m_h) 
&= 
5.9086_{bb}
\,-\,
\alpha_s\, 18.447_{bb}\,
\,+\, \alpha_s^2\, \big( -70.772_{bb} \,+\, 3.3951_{bt} \big) \nonumber\\
& \,+\, \alpha_s^3\, \big( -235.1(2)_{bb}\,+\, 8.1786_{bt}\,+\, 4.6073_{tt} \big)  \nonumber\\
& \,+\, \alpha_s^4\, \big( -904.9(9)_{bb}\,-\, 20.007_{bt}\,+\, 42.948_{tt} \big) 
\end{align}
with a conventional scale uncertainty of $\pm 2.4 \% $ (corresponding to the variation of the renormalization scale $\mu$ from $m_h/2$ to $2\, m_h$) which is an order of magnitude larger than its $\MSbar$ counterpart~\eqref{eq:totalres}. 
The numerical value for $\Gamma^{os}_{b\bar{b}X}$ at smaller renormalization scales is closer to the perturbatively much more stable $\overline{\Gamma}_{b\bar{b}X}$; 
more specifically, $\Gamma^{os}_{b\bar{b}X}(\mu=m_h/2) = 2.466$~MeV barely touches the value $\overline{\Gamma}_{b\bar{b}X}(\mu=m_h)$ in eq.~\eqref{eq:totalres}.

In fact, we did not have the results for the $y_b y_b$-component with the exact full $m_b$-dependence beyond $\mathcal{O}(\alpha_s^2)$ (a partial $\mathcal{O}(\alpha_s^3)$ correction with $m_b$-dependence was explicitly determined but only for validation purposes). 
The numerical values of the perturbative coefficients in the on-shell scheme can be considerably modified by the non-power-suppressed mass logarithms, which are however absent in the thoroughly $\MSbar$ rewritten form.
Consequently, the finite $m_b$ effects in the perturbative coefficients for the $y_b y_b$-component in eq.~\eqref{eq:totalres_breakdown} are suppressed by $\bar{m}^2_b/m^2_h \sim \mathcal{O}(0.001)$.\footnote{We have verified that, using the $\mathcal{O}(\alpha_s^2)$ result for the $y_b y_b$-component with full $m_b$-dependence, it is the thoroughly-$\MSbar$-rewritten form that has perturbative coefficients closer to those of its massless approximation than does the hybrid mass and Yukawa renormalization choice.}  
In view of the practical per-mille precision goal for $\HtoBBX$ in the Introduction, we thus choose to reconstruct the $\mathcal{O}(\alpha_s^3)$ and $\mathcal{O}(\alpha_s^4)$ coefficients of the on-shell result for the $y_b y_b$-component from its sufficiently accurate approximate $\MSbar$ result (with $\mathcal{O}(\alpha_s^4)$ correction taken from ref.~\cite{Baikov:2005rw}).
The numbers in parentheses for the terms with subscript $bb$ indicate the estimated numerical errors generated by this reconstruction procedure (with only partially known power-suppressed $m_b$-dependence beyond $\mathcal{O}(\alpha_s^2)$).

\section{Leading mass-suppressed logarithms in $b$-quark mass}
\label{sec:masslogs}

In the limit in which all active quark flavors, including the $b$-quark, are taken to be massless, the Higgs decay channels with $b$-quarks can no longer be fully separated from those without $b$-quarks, either experimentally or theoretically, as it is well known that the number and flavor of massless quarks are not themselves infrared-safe observables at high orders due to infrared soft and/or collinear divergences. 
It is thus expected that $\HtoBBX$ will cease to be IR finite on its own in this limit, as it can no longer be fully physically separated from those gluon-dominated hadronic Higgs decay modes without $b$-quarks in the final state.
Accordingly, the fixed-order QCD corrections to the inclusive $\Gamma_{b\bar{b}X}$ start to develop actual divergences of IR origin, which cannot be resummed by changing the Yukawa coupling renormalization scheme;
if the $b$-quark mass $m_b$ is kept small but nonzero, it effectively plays the role of a regulator, and these IR divergences can manifest themselves as logarithmic dependence on $m_b$.

\subsection{Inclusive $\HtoBBX$ and $H \to gg+X_{light}$}
\label{subsec:H2bbggsLLD}

The QCD corrections to a scalar-scalar correlator defined with $\MSbar$-subtracted scalar operators remain finite in the massless quark limit~\cite{Baikov:2005rw}, free of logarithmic singularities in quark masses, complying with the Kinoshita–Lee–Nauenberg theorem.  
In QCD the scalar operator renormalization constant shares the same UV poles as the mass renormalization constant. 
Accordingly, the finite $\MSbar$-to-pole mass-conversion factor supplies all explicit non-$m_b$-power-suppressed $m_b$-logarithmic terms up to $a_s^n\ln^n(m_b^2/\mu^2)$ at order $a_s^n$ in the $y_by_b$-dependent inclusive decay-width $\Gamma_{b\bar{b}X}\big|_{y_by_b}$  with an on-shell renormalized $b$-quark Yukawa coupling~\cite{Vainshtein:1980ea,Braaten:1980yq,Inami:1982xt,Kniehl:1994ju}.
(Here and below $a_s\equiv\alpha_s/(4\pi)$.)
On the other hand, changing the mass-renormalization schemes for the $b$-quark propagator masses (including the on-shell cut ones) affects only the relatively $m_b$-power-suppressed terms in the $y_by_b$-contribution, and consequently leaves only a minor impact on this piece as $m^2_b/m^2_h$ is very small.
Therefore, one can conclude that all explicit non-$m_b$-power-suppressed logarithmically-singular terms $\mathcal{O}\big(a_s^n\, \ln^n(m_b^2/m_h^2)\big)$ at $\mu = m_h$ in the large $m_h/m_b$ limit that are present in the inclusive $\Gamma_{b\bar{b}X}\big|_{y_by_b}$ with $b$-quark Yukawa renormalized in a non-$\MSbar$ scheme, such as the on-shell mass or the $\sigma$-mass~\cite{Chen:2025iul,Chen:2025zfa} scheme, may be resummed up again leading to a factor that effectively converts the non-$\MSbar$ $b$-quark Yukawa coupling back to the $\MSbar$ one at $\mu = m_h$~\cite{Braaten:1980yq}.
~\\

The explicit determination of the quark mass effects in $\mathcal{O}(\alpha_s^2)$ corrections to hadronic Higgs decay rates in refs.~\cite{Chetyrkin:1995pd,Larin:1995sq} revealed the appearance of additional logarithms in $m_s \equiv m^2_b/m^2_h$ --- raised to higher powers --- in the quark-mass power-suppressed contributions, namely $ m_s\, L_m^2$ with $L_m \equiv \ln(m_s)$. 
They were attributed to the separation of the pure gluon final state from the $b$-quark final states~\cite{Chetyrkin:1995pd,Larin:1995sq}, since they are absent in the coefficient of the leading $m_b^2$ term of the total hadronic Higgs decay rate (explicitly determined through $\mathcal{O}(\alpha_s^4)$~\cite{Davies:2017xsp}). 
Therefore, knowledge of the structure of this kind of $m_s\, a_s^L\, \ln^{2L}(m_s)$ terms in the inclusive $H \rightarrow gg + X_{light}$, which is simpler to calculate through expansion~\cite{Chetyrkin:1995pd,Larin:1995sq}, will tell us what happens to $\HtoBBX$ regarding this aspect. 
(In this interference channel the counting $a_s^L L_m^{2L}$ refers to the corrections with the Wilson coefficients factored out.)

These mass-suppressed double-logarithmic corrections in the IR-subtracted on-shell Higgs-gluon form factor were analyzed systematically in ref.~\cite{Liu:2017vkm} in the high-energy limit. They are induced by a (single) virtual soft-quark exchange followed by towers of soft-gluon exchanges between the hard eikonal lines. 
It was proved~\cite{Liu:2017vkm} that all $m_s\,a_s^L\, \ln^{2L}(m_s)$ terms in the $L$-loop corrections to the IR-subtracted Higgs-gluon form factor can be resummed into the following simple factor:  
\begin{equation}\label{eq:gfunction}
 g(z) \equiv \sum_{j=0}^{\infty}\frac{2^{j+1} j!}{(2j+2)!}\, z^j 
 \,=\, 1+\frac {z}{6}+\frac{z^2}{45}+\cdots,\quad \text{with } z=(C_A-C_F)\, a_s\, L_m^2, 
\end{equation}
which multiplies the high-energy limit of the leading-order one-loop Higgs-gluon form factor $\propto a_s\,T_F\,\delta^{ab}\, m_s\, L_m^2$ for external gluon colors $a,b$. 
See refs.~\cite{Liu:2020tzd,Anastasiou:2020vkr} for an all-order resummation formula extended to cover the next-to-leading logarithmic terms, i.e.~terms like $m_s\,a_s^L\, L_m^{2L-1}$, at the same leading power in the mass suppression in this form factor. 
(See ref.~\cite{Ghira:2023bxr} for a recent systematic study of the resummation of large logarithms in the \textit{differential} Higgs decay rates.)
~\\

The $y_b y_b$ part of $\HtoBBX$ is completely dominated by the limit with massless $b$-quark propagators, i.e.~the contribution not suppressed by powers in the propagator mass $m_b$. The effect of the $m_b$-subleading $a_s^L\, L_m^{2L}$-type corrections is very small and these corrections start only at two loops~\cite{Liu:2017vkm}. 
On the other hand, this class of contributions appears at leading power in the $y_b y_t$ part (with the effective Higgs-gluon vertices), where one additional chirality flip induced by the $b$-quark propagator mass is necessary to have a non-vanishing Dirac trace over this fermion chain.  
From the results expanded in the small mass for the $y_b y_t$ part through $\mathcal{O}(\alpha_s^4)$, we find the following expressions for the $m_s\,a_s^L\,  L_m^{2L}$-type corrections:
\begin{equation}\label{eq:LLinbbXybyt}
\Gamma^{LL}_{b\bar{b}X}\big|_{y_b y_t} 
=  \Gamma^{0,LL}_{b\bar{b}X}\big|_{y_b y_t} \,
\Big( 
1 \,+\, a_s\, L_m^2\, \frac{1}{6} \,\big(C_A-C_F\big)\,   
\,+\, 
a_s^2\, L_m^4  \big(\, \frac{1}{72} C_A^2  - \frac{1}{30}  C_A C_F + \frac{1}{45}  C_F^2  \,\big)
\,+\, \mathcal{O}(\alpha_s^3)
\Big),
\end{equation}
with the leading-order one-loop expression $\Gamma^{0,LL}_{b\bar{b}X}\big|_{y_b y_t} \propto \,a_s\,C_F\, m_s\, L_m^2$ in the small $m_s$ limit (with the Wilson coefficients $C_1 \, C_2$ suppressed here).   
The next-to-leading-order correction in~\eqref{eq:LLinbbXybyt} agrees with the previous result of ref.~\cite{Wang:2024ilc} and coincides with the $\mathcal{O}(\alpha_s)$ expanded term in~\eqref{eq:gfunction}. 
We find, however, that the coincidence no longer holds starting at relative $\mathcal{O}(\alpha_s^2)$ except for the purely Abelian component, i.e.~the terms surviving at $C_A \rightarrow 0$.

As a consistency check, we have also computed the result expanded in the small mass through $\mathcal{O}(\alpha_s^4)$ for the $y_b y_t$ part of the Higgs decays into massless final states, i.e.~gluons and light quarks without $b$-quarks, denoted by $\Gamma_{X_{light}}\big|_{y_b y_t} $. 
The corresponding contributions involve a completely different set of master integrals but are computationally much simpler than those in the above $\Gamma_{b\bar{b}X}\big|_{y_b y_t} $, because only massless lines are cut and the
separation required for the different massive bottom-quark final states is absent. 
Keeping only the $m_s\,a_s^L\,  L_m^{2L}$-type corrections, we obtain 
\begin{equation}\label{eq:LLinggXybyt}
\Gamma^{LL}_{X_{light}}\big|_{y_b y_t} 
=  \Gamma^{0,LL}_{X_{light}}\big|_{y_b y_t} \,
\Big( 
1 \,+\, a_s\, L_m^2\, \frac{1}{6} \,\big(C_A-C_F\big)\,   
\,+\, 
a_s^2\, L_m^4  \big(\, \frac{1}{72} C_A^2  - \frac{1}{30}  C_A C_F + \frac{1}{45}  C_F^2  \,\big)
\,+\, \mathcal{O}(\alpha_s^3)
\Big),
\end{equation}
which has exactly the same perturbative factor as in~\eqref{eq:LLinbbXybyt} --- through the available order $\mathcal{O}(\alpha_s^2)$ --- but has an exactly opposite leading-order term, $ \Gamma^{0,LL}_{X_{light}}\big|_{y_b y_t}  = - \Gamma^{0,LL}_{b\bar{b}X}\big|_{y_b y_t}$.
Therefore, all $m_s\, a_s^L\,  L_m^{2L}$-type corrections through the order shown in the $y_b y_t$-part of the total hadronic Higgs decay width cancel in the sum of~\eqref{eq:LLinbbXybyt} and~\eqref{eq:LLinggXybyt}, namely between the cuts going through at least one pair of massive $b$-quarks and the complementary ones without going through any massive quarks. 
This complies with the expectation~\cite{Chetyrkin:1995pd,Larin:1995sq} based on the KLN theorem,  which can be inferred through the explicit $\mathcal{O}(\alpha_s^4)$ verification~\cite{Davies:2017xsp}.

For further validation, we isolated the subset of two-parton contributions to $\Gamma^{LL}_{X_{light}}\big|_{y_b y_t}$ in~\eqref{eq:LLinggXybyt} that corresponds exactly to the Higgs-gluon form-factor contribution~\cite{Czakon:2020vql}.
With Catani's IR subtraction~\cite{Catani:1998bh}, the factor~\eqref{eq:gfunction} is reproduced through the order $\mathcal{O}(\alpha_s^2)$ considered here. 
Moreover, we find that the same highest double-logarithmic factor also appears when using the $\MSbar$ IR subtraction~\cite{Becher:2009cu}, \textit{provided} that no artificial $\ln(m_b^2/m_h^2)$ is introduced by rewriting $\ln(\mu^2/m_h^2) = \ln(\mu^2/m_b^2) + \ln(m_b^2/m_h^2)$, namely all $m_b^2$-dependence in the arguments of these logarithmic terms shall not be written in the combination $\mu^2/m_b^2$ (i.e.~the mass logarithms are counted at fixed $\mu^2/m_h^2$).
It is straightforward to see that the structure of the highest $m_s\, a_s^L\,  L_m^{2L}$-type corrections will not be affected by different quark mass or Yukawa renormalization schemes, which, however, matter for the lower `next-to-leading' logarithmic terms~\cite{Liu:2020tzd,Anastasiou:2020vkr}.
A detailed cut anatomy shows that all Abelian components, i.e.~pure $C_F$ parts, in~\eqref{eq:LLinggXybyt} come only from the two-cut configuration; 
in other words, the leading double-logarithmic contributions from the real-radiation diagrams all feature $C_A$-dependence.
One technical point worth mentioning here is that the $\epsilon$-suppressed terms of the one-loop expression $\Gamma^{0}_{X_{light}}\big|_{y_b y_t}$ beyond $\mathcal{O}(\epsilon^2)$ are not needed in the finite 4-dimensional $\mathcal{O}(\alpha_s^4)$ result for $\Gamma_{X_{light}}\big|_{y_b y_t} $; 
they are, however, involved in the finite remainder of the IR-subtracted two-parton contribution to  $\Gamma_{X_{light}}\big|_{y_b y_t}$ at $\mathcal{O}(\alpha_s^4)$.

\subsection{Conjecture on the leading mass logarithm in $\ggZHs$}
\label{subsec:conjectureLLD}

At first sight, there does not seem to be an obvious connection between Higgs decays and the associated $ZH$ production from gluon fusion regarding the mass-suppressed double-logarithmic corrections in the high-energy limit.
\textit{Without} making any technically complicated regional analysis or analysis based on soft-collinear effective field theory, such as those used for Higgs-gluon/photon form factors in refs.~\cite{Liu:2017vkm,Anastasiou:2020vkr,Liu:2020tzd}, we try to demonstrate that it may be feasible to infer this information at least for $gg \rightarrow Z^{*}H$ with a generic (off-shell) Z-boson and (soft) Higgs $H$ in the high-energy limit simply by utilizing the low-energy Higgs theorem~\cite{Shifman:1979eb,Vainshtein:1980ea,Gunion:1989we,Kniehl:1994ju} together with a peculiar invariance feature noted below for this class of terms. 
~\\

Consider QCD corrections to the amplitude of the associated $Z^* H$ production, with generic momenta $q \equiv p_Z$ and $k \equiv p_H$ (i.e.~not necessarily on shell), from on-shell gluon fusion with $p_1^2=p_2^2=0$ at leading perturbative order in the electroweak coupling. 
Let us denote by $\Gamma_{Z^*H}^{\mu_1 \mu_2 \nu}(p_1,p_2,q)$ the color and polarization-vector stripped tensor amplitude with the open Lorentz index $\nu$ associated with the Z boson.
With a trivial color factor, charge-conjugation invariance implies that only the axial-current component of the coupling between the quark and the Z boson contributes to $\Gamma_{Z^*H}^{\mu_1 \mu_2 \nu}(p_1,p_2,q)$, which thus must feature one Levi-Civita tensor.
The weak-isospin assignment of quarks then implies that  $\Gamma_{Z^*H}^{\mu_1 \mu_2 \nu}(p_1,p_2,q)$ depends on the differences between the quark masses within the same weak-isospin doublet or generation.   
We take the usual approximation in which, of the six quark flavors, only the $t$-quark, denoted by $Q$ here and below, has a non-zero mass $m_Q$ and Higgs Yukawa coupling $y_Q = - m_Q/v$, with $v$ the Higgs vacuum expectation value. 
Consequently,  $\Gamma_{Z^*H}^{\mu_1 \mu_2 \nu}(p_1,p_2,q)$ receives non-vanishing contributions only from the third quark generation and depends on $m_Q$. It vanishes at $m_Q = 0$.
In the following discussion, an overall electroweak coupling including $1/v$ is omitted, as it is irrelevant to the discussion here.  
Unless qualified otherwise, ``power suppression'' means (additional) powers of $m_s \equiv m_Q^2/s$ with $s = (p_1 + p_2)^2$.  
(With a slight abuse of notation, we recycle the notation $m_s$ after the replacement $m_b^2/m_h^2 \rightarrow m_Q^2/s$, and write $L_m=\ln m_s$.)
The invariant squares of the momenta $q^2$ and $k^2$ need not be equal to the squared physical masses of the Z and Higgs bosons, respectively, and in particular, $q^2/s$ need not be small.

Depending on whether the Yukawa-vertex coupling $y_Q$ with the external Higgs boson directly appears in Feynman diagrams, the QCD corrections to $\Gamma_{Z^*H}^{\mu_1 \mu_2 \nu}(p_1,p_2,q)$ can be separated into two parts: the $2$-to-$2$ amplitude $\Gamma_{Z^*H:y_Q}^{\mu_1 \mu_2 \nu}(p_1,p_2,q)$ with the Higgs Yukawa vertex and the remaining $2$-to-$1$ amplitude $\Gamma_{Z^*}^{\mu_1 \mu_2 \nu}(p_1,p_2,q)$. 
For $m_h \neq 0$, the special kinematic configuration of $k^{\mu} = 0$ corresponds to an off-shell \textit{soft} Higgs insertion accompanied by an energetic off-shell Z boson. 
In fact, as constrained by the Landau-Yang theorem, the $\nu$-index of $\Gamma_{Z^*}^{\mu_1 \mu_2 \nu}(p_1,p_2,q)$ shall be carried by $q^{\nu}$ in this kinematic limit (after contraction with the gluon polarizations), so this tensor has a vanishing contraction with any Lorentz vector orthogonal to $q^{\nu}$.   
Now, by virtue of the well-known algebraic identity $m \frac{\partial\, }{\partial\, m } \frac{i}{\slashed{p} - m} = \frac{i}{\slashed{p} - m} \big(-i \, m \big) \frac{i}{\slashed{p} - m}$, 
it is straightforward to see diagrammatically that $\Gamma_{Z^*H:y_Q}^{\mu_1 \mu_2 \nu}(p_1,p_2,q \to p_1+p_2)$ at zero Higgs momentum can be related to the logarithmic bare-mass ($m^0_Q$) derivative of $\Gamma_{Z^*}^{\mu_1 \mu_2 \nu}(p_1,p_2,q)$: 
\begin{equation}\label{eq:bareLET}
\begin{aligned}
\Gamma_{Z^*H:y_Q}^{\mu_1 \mu_2 \nu}(p_1,p_2,q \to p_1+p_2)\, \propto\, m^0_Q \frac{\partial}{\partial\, m^0_Q} \Gamma_{Z^*}^{\mu_1 \mu_2 \nu}(p_1,p_2,q)\,,
\end{aligned}
\end{equation}
where the $\frac{\partial}{\partial\, m^0_Q}$ applies only to the mass from the quark propagators.
This relation can be viewed as a special case of the low-energy Higgs theorem~\cite{Shifman:1979eb,Vainshtein:1980ea,Gunion:1989we,Kniehl:1994ju}.
No additional external renormalization is needed for the bare-mass logarithmic derivative $m^0_Q \frac{\partial}{\partial\, m^0_Q}$.
With a mass-independent mass renormalization, such as the $\MSbar$ subtraction, $m^0_Q \frac{\partial}{\partial\, m^0_Q}$ equals $\bar{m}_Q \frac{\partial}{\partial\, \bar{m}_Q}$ with $\MSbar$-subtracted mass $\bar{m}_Q$. 
Recall from the previous subsection that the structure of the highest $m_s\, a_s^n\,  L_m^{2n}$-type corrections will not be affected by these quark mass or Yukawa scheme conversions, and hence we suppress explicit reference to this, unless specification is required for clarity, to simplify the following discussion.

Now comes our next key observation, the \textit{invariance} property of the linear mass-power-suppressed double logarithms $ m_Q L_m^{2n}$ under a logarithmic mass derivative: 
\begin{equation}\label{eq:LDLsInvariance}
m_Q \frac{\partial }{\partial m_Q} \Big(\, m_Q L_m^{2n} \Big) =  m_Q L_m^{2n} \, + \, 4 n\, m_Q L_m^{2n-1}
\end{equation}
where the coefficient of the highest $ m_Q L_m^{2n}$ term is a constant  \textit{independent} of the loop-order $n$ whereas the coefficients of the sub-leading logarithms vary with $n$.  
In~\eqref{eq:LDLsInvariance}, $m_Q$ refers to the quark mass that is subject to the differentiation in~\eqref{eq:bareLET}. 
Consequently, $\Gamma_{Z^*H:y_Q}^{\mu_1 \mu_2 \nu}(p_1,p_2,q \to p_1+p_2)$ must share the same 
structure of the $m_s \, a_s^n\,  L_m^{2n} $-type corrections as that in $\Gamma_{Z^*}^{\mu_1 \mu_2 \nu}(p_1,p_2,q)$ by virtue of the relation~\eqref{eq:bareLET}.
To be more specific, suppose the leading-logarithmic series at the first quark-mass power appearing in $\Gamma_{Z^*}^{\mu_1 \mu_2 \nu}(p_1,p_2,q)$ can be written as 
\begin{equation}\label{eq:genericLDLpattern}
\Gamma_{Z^*}^{\mu_1 \mu_2 \nu}(p_1,p_2,q)\big|_{LL} = K\, \sum_{n=1}^{\infty} c_n\, m_s \, a_s^n\, \ln^{2 n}(m_s) 
\end{equation}
with \textit{mass-independent} $c_n$, $c_1\ne0$, and an overall mass-independent $K$ containing all remaining factors in the leading-order (one-loop) expression.
Then the highest double logarithms at linear order in the mass power in $\Gamma_{Z^*H:y_Q}^{\mu_1 \mu_2 \nu}(p_1,p_2,q \to p_1+p_2)$ can be described by the same series $\sum_{n=1}^{\infty} c_n\, m_s \, a_s^n\, \ln^{2 n}(m_s) $, following from~\eqref{eq:bareLET} and~\eqref{eq:LDLsInvariance}.  
Note that this claim remains valid irrespective of how the series of mass-independent $c_n$ varies with $n$. 
However, it does not concern any lower powers of logarithms (at the same quark-mass order)  and does not exclude the possible cancellation of these $ m_s \, a_s^n\,\ln^{2 n}(m_s)$-type logarithms in certain specific combinations or projections of these two tensor amplitudes. 
A particular example for the series $\{ c_n \}$ could be 
$$\sum_{n=1}^{\infty} c_n\, m_s \, a_s^n\, \ln^{2 n}(m_s)  =  c_1\, a_s\, m_s \ln^{2}(m_s) \, g(z)$$ with $g(z)$ and $z = (C_A-C_F)\, a_s\, L_m^2$ defined in~\eqref{eq:gfunction}.

We then investigate the concrete form of $\Gamma_{Z^*}^{\mu_1 \mu_2 \nu}(p_1,p_2,q)\big|_{LL}$ by explicitly extracting all $ m_s \, a_s^n\,\ln^{2 n}(m_s)$-type corrections up to three loops in QCD.
With the constraint from the Landau-Yang theorem taken into account, $\Gamma_{Z^*}^{\mu_1 \mu_2 \nu}(p_1,p_2,q)$ has essentially just one form factor that can be further related to the simpler pseudo-scalar-gluon form factor by virtue of the partial conservation equation for the non-anomalous axial current,  
\begin{equation}\label{eq:PCAC}
 \partial_{\nu} J_{Z,axi}^{\nu} = 2\, a_Q\, m_Q \bar{\psi}_Q i\gamma_5 \psi_Q
\end{equation}
where $J_{Z,axi}^{\nu} = \sum_f a_f \bar{\psi}_f\, \gamma^{\nu} \gamma_5\, \psi_f$, with the weak-isospin charge $a_f=T_3^f$, is summed over the complete anomaly-free weak-isospin doublet.\footnote{Combined with the decomposition for the longitudinal polarization vector $\varepsilon_L^\rho=q^\rho/M_Z+r^\rho $ (for an on-shell $Z$ with $r^\rho=\mathcal O(M_Z/E_Z)$ at high energy), the partially conserved axial-current equation~\eqref{eq:PCAC} offers a simple way to appreciate the Goldstone equivalence theorem~\cite{Cornwall:1974km,Vayonakis:1976vz,Lee:1977eg,Chanowitz:1985hj} as far as the pure QCD corrections are concerned. (Extension to the Standard Model including all electroweak corrections requires the full machinery as developed in refs.~\cite{Cornwall:1974km,Vayonakis:1976vz,Lee:1977eg,Chanowitz:1985hj}.)}
If the pseudoscalar matrix element is used in~\eqref{eq:bareLET}, the mass derivative acts on its product with the explicit $m_Q$ in~\eqref{eq:PCAC}.
The technical calculation of the pseudo-scalar-gluon form factor parallels that for the parity-even Higgs case. 
Eventually, we reproduced exactly the same factor~\eqref{eq:gfunction} through the order $\mathcal{O}(\alpha_s^2)$ considered here, after renormalization and IR subtraction similar to those for the Higgs form factor discussed in the previous subsection~\ref{subsec:H2bbggsLLD}. 
This fixed-order result thus strongly suggests that the factor~\eqref{eq:gfunction} holds for the pseudo-scalar-gluon form factor at higher loops~\cite{Liu:2017vkm}, and hence for $\Gamma_{Z^*}^{\mu_1 \mu_2 \nu}(p_1,p_2,q)\big|_{LL}$, as well as $\Gamma_{Z^*H:y_Q}^{\mu_1 \mu_2 \nu}(p_1,p_2,q \to p_1+p_2)$, especially in view of the fact that the eikonal dressing~\cite{Liu:2017vkm} does not depend on the spin and parity of the scatterer.

In addition to the gluon-gluon form factor for the pseudo-scalar, whose interference with the effective pseudoscalar-gluon amplitude gives the two-cut virtual contribution linear in the light-quark form factor to the decay of the pseudo-scalar into light hadron states, we have also computed the contributions from other decay final states with additional real radiation up to $\mathcal{O}(\alpha_s^4)$, and uncovered the same factor 
$$
\Big( 
1 \,+\, a_s\, L_m^2\, \frac{1}{6} \,\big(C_A-C_F\big)\,   
\,+\, 
a_s^2\, L_m^4  \big(\, \frac{1}{72} C_A^2  - \frac{1}{30}  C_A C_F + \frac{1}{45}  C_F^2  \,\big)
\,+\, \mathcal{O}(\alpha_s^3)
\Big)
$$
as in the case of Higgs decay $\Gamma^{LL}_{X_{light}}\big|_{y_b y_t}$ in~\eqref{eq:LLinggXybyt}.
~\\

Based on the above investigation, a conjecture is made: the structure of the leading quark-mass-suppressed double-logarithmic QCD corrections to the IR-subtracted $gg \rightarrow Z^{*}H$ with an off-shell Z-boson and (soft) Higgs in the high-energy limit can be described by the factor~\eqref{eq:gfunction}, based on the well-known low-energy Higgs theorem~\cite{Shifman:1979eb,Vainshtein:1980ea,Gunion:1989we,Kniehl:1994ju} and the newly noted invariance property of linear propagator-mass power suppressed double logarithms as well as the explicitly validated $\mathcal{O}(\alpha^4_s)$ results for a \textit{pseudo-scalar} partial hadronic decay. 
For a kinematically crossed process of $\ggZHs$, namely an off-shell Z boson decaying into light hadronic states plus a (soft) Higgs $H$, our reasoning above would imply that the factor quoted in~\eqref{eq:LLinggXybyt}, explicitly determined here through relative $\mathcal{O}(\alpha_s^2)$, should apply to the corresponding interference. 
It is important to note that extrapolation to the more generic or less exceptional kinematic configuration with a hard-recoiling Higgs boson or a physical on-shell Z-boson is not transparent and not established in the above analysis, and hence the extension of the above claim to the usual $\ggZH$ process also remains conjectural. 
On the other hand, the explicitly expanded two-loop results for $\ggZH$ in~\cite{Davies:2020drs,Chen:2022rua} provide support for this extension, albeit only to next-to-leading perturbative order, i.e.~$\mathcal{O}(\alpha_s)$ relative to the leading perturbative order.

Last but not least, although not the main motivation behind this study, it is worth pointing out that the strong leading double-logarithmic dependence on the internal ($t$-)quark masses in the associated $ZH$ production from gluon fusion is currently an important source of the theoretical uncertainty for this channel at the LHC and HL-LHC~\cite{Chen:2022rua,CampilloAveleira:2025rbh}. 
The novel insight revealed in the above analysis may be useful beyond this particular process considered here.

\section{Issues and resolutions in direct computations using a \textit{non-pole} mass}
\label{sec:NPmassscheme}

This section is devoted to a discussion of how the perturbative results for $\HtoBBX$ in HEFT with a \textit{non-pole} mass for the $b$-quark, such as the $\MSbar$ and $\sigma$-mass of the $b$-quark, can be derived \textit{directly} without any explicit reference to the pole mass both conceptually and technically from the outset.\footnote{By `directly', we mean, for example, computing the QCD corrections to the squared amplitudes of $\HtoBBX$ with massive final-state $b$-quarks renormalized with the $\overline{\mathrm{MS}}$ mass, without relying on first taking explicit pole-mass-scheme results  as inputs or first determining the full forward loop amplitude and then applying the optical theorem.}
Subtle technical issues arising from this direct treatment, such as treating multiple propagators simultaneously on shell in modulus-squared amplitudes, are exposed and addressed, which concern the all-order cancellation of intermediate infrared power divergences --- generated in multiple derivatives of self-energy functions due to the use of a non-pole mass for the $b$-quark in this direct computation --- as well as the cancellation of the ill-defined distribution terms (in the presence of absorptive parts in the self-energy functions) when a \textit{non-pole} mass is employed from the outset. 
This feasibility is crucial for the self-consistency of a physical theory, since the pole mass for a quark, although defined and infrared-finite at each fixed perturbative order~\cite{Veltman:1992tm,Breckenridge:1994gs,Kronfeld:1998di,Gambino:1999ai}, has no non-perturbative definition as the mass of an isolated colored particle (due to color confinement), and its all-order perturbative relation to a short-distance mass has a leading infrared renormalon ambiguity~(see~\cite{Bigi:1994em,Beneke:1994sw,Beneke:1994rs,Smith:1996xz}). 
In this regard, it is interesting to note that there do exist gauge-invariant, renormalization/regularization scheme and scale independent mass definitions for heavy quarks that are also free from the leading IR-renormalon ambiguity, in particular, the trace-anomaly-subtracted $\sigma$-mass~\cite{Chen:2025iul,Chen:2025zfa}. 
This heavy-quark mass may be interpreted as a residual Higgs-generated mass for a heavy quark obtained by subtracting away the trace-anomaly contribution from its perturbative pole mass, unique for each flavor, which can also be determined from lattice QCD through an intermediate regularization-independent renormalization and continuum perturbative matching~\cite{Chen:2025zfa}.
As such, it can serve as a possible common reference mass scheme for comparing and/or combining heavy-quark masses determined initially in different schemes.

\subsection{Perturbative transformation between mass schemes}
\label{subsec:masstransformula}

Perturbative results for heavy-quark production (i.e.~with massive quarks in the final external states) and decay width in terms of the $\overline{\mathrm{MS}}$ mass, such as $\overline{\Gamma}_{b\bar{b}X}$ in~\eqref{eq:totalres}, are sometimes regarded or formulated as merely a secondary mathematical exercise reformulating the on-shell results, without acquiring independent --- let alone primary --- physical significance from the outset. 
We wish to correct this viewpoint by using the Higgs decay width $\overline{\Gamma}_{b\bar{b}X}$ into massive $b$-quarks as a prototype example, exposing and resolving subtle technical issues arising from this direct treatment.

Let us first explain why it is more convenient or preferred to derive the fixed-order perturbative result for $\Gamma_{b\bar{b}X}$ using the pole-mass renormalization scheme.
To this end, recall the complete (connected) two-point Green's function $G_{B}$ for a fermion may be defined as 
\begin{equation}\label{eq:dysonseries}
 G_B(\slashed p)=\frac{1}{\slashed p-m_B-\Sigma_B(\slashed p,m_B)}
 =\frac{1}{\slashed p-m_R}\sum_{n\geq0}
 \left[\frac{m_B+\Sigma_B(\slashed p,m_B)-m_R}{\slashed p-m_R}\right]^n 
\end{equation}
where $m_B = Z_m\, m_R$ with the subscripts $B$ and $R$ denoting bare and renormalized quantities. 
With a physical or time-like momentum, $\partial_{\slashed p}= 2 \slashed{p}\,\partial_{p^2}$ acts on the proper (1PI) self-energy $\Sigma_B(\slashed p,m_B)$ at fixed $m_B$, and gives the Taylor expansion about $\slashed p=m_R$ or $p^2 = m_R^2$:
\begin{equation}\label{eq:propshift}
 \frac{m_B+\Sigma_B(\slashed p,m_B)-m_R}{\slashed p-m_R}
 =\frac{\delta m}{\slashed p-m_R}+C_0+C_1(\slashed p-m_R)+\cdots ,
\end{equation}
where $\delta m \equiv m_B+\Sigma_B(m_R,m_B)-m_R$ and $C_i=\left.\partial_{\slashed p}^{\,i+1}\Sigma_B(\slashed p,m_B) \right|_{\slashed p=m_R}/(i+1)!$.\footnote{This asymptotic on-shell series expansion can be reliably performed in spite of the potential IR divergences in this limit, provided the faithful representations for the dimensionally-regularized loop integrals are used, e.g.~their generalized power-logarithmic series~\eqref{eq:z-expansion-generic} retaining the full (non-algebraic) regulator $\epsilon$-dependence (especially those corresponding to the regions in the expansion-by-region analysis~\cite{Beneke:1997zp,Smirnov:2002pj,Pak:2010pt,Ma:2023hrt} that do not admit pure Taylor power series).} 
Eq.~\eqref{eq:propshift} helps to illustrate what really makes special the on-pole-mass-shell (OMS) renormalization:
it is characterized by $\delta m=0$ and hence the absence of multiple poles in OMS renormalization.
To be more specific, in the limit $\slashed p \rightarrow m_R = m_p$, only the $C_0$ term in~\eqref{eq:propshift} contributes, which is nothing but related to the usual OMS quark-field renormalization constant $Z_{\psi}^{oms}$ by  
$$C_0 \equiv \frac{\partial\, \Sigma_B(\slashed{p},\, m_B)}{\partial\, \slashed{p}} \Big|_{\slashed{p} = m_p} = 1 - 1/Z_{\psi}^{oms}.$$
A direct consequence of this is that the S-matrix element with OMS can be expressed as the corresponding bare amputated Green function (i.e.~with the full two-point propagators associated with the external legs removed) multiplied by $\sqrt{Z_\psi^{oms}}$ per leg and evaluated at OMS external momenta.

In contrast, at a generic on-propagator-mass shell (OPS), $\slashed p \rightarrow m_R$($\neq m_p$), a non-pole mass, such as $\overline{m}$ or $m_{\sigma}$,  generally leaves $\delta m\ne0$. 
The \textit{zero} of the inverse propagator gives 
$$m_p-m_R = \Sigma_B(m_p,m_B)-\Sigma_B(m_R,m_B) + \delta m $$ 
connecting the finite mass-shift $m_p-m_R$ to the residue $\delta m$ in terms of $\Sigma_B$. 
Powers of $\delta m/(\slashed p-m_R)$ in~\eqref{eq:dysonseries} now produce higher
poles, picking up $C_i$ at sufficiently high orders as $\slashed{p} \rightarrow m_R$, which makes the direct computation of quantities with these high-power poles more involved than in OMS.
Consequently, S-matrix elements, defined initially by 
the LSZ reduction formula at the physical pole, when expanded directly about the OPS no longer take the above neat product form in terms of just amputated Green functions and external field renormalization factors. 
In other words, one-particle-reducible diagrams with self-energy corrections on external legs shall be included consistently, since on-shell amputated diagrams alone are no longer enough. The external-leg corrections contain \textit{coincident cut propagators} with the same OPS momentum (but possibly different Feynman $i\varepsilon$ prescriptions) leading to integrals with multiple on-shell poles at the integrand level. 
As we will demonstrate later in subsection~\ref{subsec:CCP}, for real-valued $\Sigma_B(m_p,m_B)$, they lead to the derivatives of the on-shell Dirac-$\delta$ constraint, but only after a proper sum. 
~\\

The perturbative functions of physical observables and well-defined S-matrix elements in terms of the bare Lagrangian parameters, e.g.~couplings and masses, typically feature divergences of ultraviolet origin. 
The change of the functions' variables or parameters to some different finite sets, either the renormalized theory parameters defined through certain renormalization conditions or additional well-defined physical observables, becomes necessary. 
If we know the exact solution for the S-matrix element in a \textit{renormalizable} theory, different choices of subtraction prescriptions or renormalization conditions defining the Lagrangian parameters do not cause any genuine difference in the resulting values, although its functional form in the renormalized parameters differs in general. 
Once confined to fixed-order perturbative treatment, different Lagrangian renormalization conditions can lead to technical differences in the numerical results for physical quantities, which signal the missing or incomplete higher-order perturbative effects.

Specialized to the decay width of $\HtoBBx$, write its dependence on the bare $b$-quark mass as $S(m_B)$, with all other parameter dependence suppressed for the sake of simple notation. 
Consider two mass renormalization schemes labeled by subscripts $1$ and $2$, for example one of them can be the OMS scheme, and $S_i(m_{R_i})=S(m_B)$ at $m_B=m_{R_i}Z_{m_i}(m_{R_i})$ with $Z_{m_i}=1+\mathcal O(\alpha_s)$. 
The UV divergences in $Z_{m_i}$ are regularized by the dimensional regulator $\epsilon$, with the exact dependence determined by solving the corresponding chosen mass renormalization condition. 
Note, however, that even with a fixed choice of mass renormalization condition, such as the pole mass or $\sigma$-mass~\cite{Chen:2025iul,Chen:2025zfa} there is still a choice regarding whether it is viewed as an exact equation holding and to be solved to all orders in $\epsilon$ or just in the 4-dimensional limit; 
the resulting expressions for the mass renormalization constant share the same factorized $\MSbar$ and factorized 4-dimensional finite factor but not literally the same $\mathcal{O}(\epsilon^0)$ term, and we kindly refer to section~4.2 of~\cite{Chen:2025seb} for more comments. 
Let us now derive the usual transformation formula~\eqref{eq:perturbativeRW} for obtaining a fixed-order truncated $S_2(m_{R_2})$ perturbatively from the manifestly renormalized functional form $S_1(m_{R_1})$ --- free of any bare parameters or UV-divergent terms --- and demonstrate its equivalence to its original defining form in terms of bare parameters and UV-divergent counterterms. 
(See~\eqref{eq:perturbativeRWbare} and~\eqref{eq:RWdirectequivalence} below.)

The perturbative displacement in the renormalized mass argument is 
$\delta m_R \equiv m_{R_1}(m_{R_2})-m_{R_2}$ where $m_{R_1}(m_{R_2})$ denotes $m_{R_1}$ expressed as a perturbative function of $m_{R_2}$.
With
$$
  S_2(m_{R_2}) = S_1(m_{R_1}) = S_1(m_{R_2} + \delta m_R),
$$
expanding $S_1(m_{R_2} + \delta m_R)$ as a formal perturbative series in $\delta m_R $ gives the usual perturbative transformation formula typically employed in the literature: 
\begin{align}  \label{eq:perturbativeRW}
 S_2(m_{R_2})
 &=\sum_{k\geq0}\frac{(\delta m_R)^k}{k!}\,S_1^{(k)}(m_{R_2}),
\end{align}
where a superscript $(n)$ differentiates the mass argument of the indicated function. 
Both $\delta m_R$ and $S_1^{(k)}(m_{R_2})$ are finite perturbative series in $\alpha_s$. 
This perturbative rewriting is done using the explicitly renormalized functional form $S_1$ free of any bare parameters and after cancellation of all explicit UV divergences. 
The transformation formula~\eqref{eq:perturbativeRW} is employed for deriving $\overline{\Gamma}_{b\bar{b}X}$ in~\eqref{eq:totalres_breakdown} from $\Gamma^{os}_{b\bar{b}X}$ in~\eqref{eq:totalres_breakdown_OS}, and vice versa. 
The perturbative transformation~\eqref{eq:perturbativeRW} involves only a Taylor power series expansion in the small $\delta m_R=\mathcal{O}(\alpha_s m_{R_2})$ --- taken as an intermediate step for a final perturbative-series expansion solely in $\alpha_s$ --- and must be clearly distinguished from the much more involved \textit{asymptotic} expansion in the vanishing limit of $\delta m_R$ where $\delta m_R \rightarrow 0$ is treated as completely independent of $\alpha_s$ (which would require an expansion of the type~\eqref{eq:z-expansion-generic}).

It is important, however, to note that the formula~\eqref{eq:perturbativeRW} shall \textit{not} be taken as the definition of $S_2(m_{R_2}) = S(m_B = Z_{m_2}\, m_{R_2})$, and the perturbative equivalence to the latter may be appreciated in the following way. 
Introduce the mass renormalization function in scheme 1 defined by $z_m(m_{R_1}) \equiv m_{R_1}Z_{m_1}(m_{R_1})$, and we then have $S_1(m_{R_1})=S(z_m(m_{R_1}))$ according to the definition of the renormalized function map $S_1$. 
From $m_B=z_m(m_{R_1})=z_m(m_{R_2}+\delta m_R)$, we can introduce a corresponding bare counter-part:
\begin{equation}\label{eq:RWshiftrelation}
z_m(m_{R_2}+\delta m_R)-z_m(m_{R_2}) \equiv m_B - m'_B 
\end{equation}
where $m'_B \equiv z_m(m_{R_2})$. 
If scheme 1 is OMS, $m'_B$ is the shifted bare mass for which the pole of the full propagator lies at $m_{R_2}$ (rather than the original pole-mass $m_{R_1}$). 
With $S_2(m_{R_2}) = S(m_B) = S(m'_B + z_m(m_{R_2}+\delta m_R)-z_m(m_{R_2}))$, expanding $S(m_B)$ as a formal perturbative series leads to 
\begin{align}
S_2(m_{R_2}) &=\sum_{n\geq0}\frac{( m_B - m'_B  )^n}{n!}\,  S^{(n)}(m'_B)\,.
\label{eq:perturbativeRWbare}
\end{align}
Eq.~\eqref{eq:perturbativeRWbare} must be equivalent to the usual transformation formula~\eqref{eq:perturbativeRW}, albeit not manifest in this form.
For example,  $S_1^{(k)}(m_{R_2})$ shall be UV-finite by construction, while $S^{(n)}(m'_B)$ contains UV divergences to be canceled by the implicit $Z_{m_1}^n$-factor in the associated power: 
$ m_B - m'_B \equiv z_m(m_{R_2}+\delta m_R)-z_m(m_{R_2})  = Z_{m_1}(m_{R_2})\,\delta m'_R$ with UV-finite $\delta m'_R$.
(For the schemes considered here, $Z_{m_1}$ is a mass-independent UV factor times a UV-finite mass-dependent factor, so that the common UV factor drops out of $\delta m^{\prime}_R$.)

To  establish the equivalence between the r.h.s.~of~\eqref{eq:perturbativeRWbare} and~\eqref{eq:perturbativeRW}, we need to further expand the former in powers of $\delta m_R$ through $m_B - m'_B \equiv z_m(m_{R_2}+\delta m_R)-z_m(m_{R_2})$ and rewrite the functions to introduce $S_1$. 
The derivatives involved can be conveniently tracked by introducing an auxiliary intermediate small shift $t$ in $z_m(m_{R_2}+t)-m'_B = z_m(m_{R_2}+t) - z_m(m_{R_2})$ that is $\mathcal O(t)$.  

Then the r.h.s. of~\eqref{eq:perturbativeRWbare} can be rewritten as follows:
\begin{eqnarray}\label{eq:RWdirectequivalence}
    \sum_{n\geq0}\frac{S^{(n)}(m'_B)}{n!}
       \bigl[z_m(m_{R_2}+\delta m_R)-m'_B\bigr]^n
&=&\sum_{k\geq0}\frac{(\delta m_R)^k}{k!}
\left.\frac{\mathrm d^k}{\mathrm dt^k}
       \sum_{j=0}^{k}\frac{S^{(j)}(m'_B)}{j!}
       \bigl[z_m(m_{R_2}+t)-m'_B\bigr]^j\right|_{t=0}\nonumber\\        
&=&\sum_{k\geq0}\frac{(\delta m_R)^k}{k!}
   \frac{\mathrm d^k}{\mathrm dt^k} S\big( z_m(m_{R_2} + t )\big)\big|_{t=0}\nonumber\\
&=&\sum_{k\geq0}\frac{(\delta m_R)^k}{k!}\,S_1^{(k)}(m_{R_2})
\end{eqnarray}
which becomes the r.h.s. of~\eqref{eq:perturbativeRW}.
In the second equality of~\eqref{eq:RWdirectequivalence}, the finite sum
\[
  \sum_{j=0}^{k}\frac{S^{(j)}(m'_B)}{j!} \bigl[z_m(m_{R_2}+t)-m'_B\bigr]^j
\]
is the degree-$k$ Taylor polynomial of $S$ about $m'_B$, evaluated at the auxiliary point $z_m(m_{R_2}+t)$; 
the terms suppressed are $\mathcal O\bigl([z_m(m_{R_2}+t)-m'_B]^{k+1}\bigr)=\mathcal O(t^{k+1})$ and therefore it has the same $k$-th derivative at $t=0$ as the total-sum $S(z_m(m_{R_2}+t))=S_1(m_{R_2}+t)$. 
We emphasize that both the perturbative transformation~\eqref{eq:perturbativeRW} and the above~\eqref{eq:RWdirectequivalence} entail only a Taylor power series expansion in the small $\delta m_R=\mathcal{O}(\alpha_s m_{R_2})$ taken as an intermediate function to be further expanded in $\alpha_s$, which is clearly different from a complicated \textit{asymptotic} expansion in $\delta m_R \rightarrow 0$ treated as completely independent of $\alpha_s$ (hence a double series expansion at least). 
~\\

If the scheme 1 is OMS, i.e.~$m_{R_1} = m_p$, and the scheme 2 is a non-pole mass scheme, say  ~$m_{R_2} = \overline{m}$, the technical advantage of employing the perturbative transformation formula~\eqref{eq:perturbativeRW} to derive the fixed-order $\overline{\Gamma}_{b\bar{b}X}$ from the renormalized finite function $\Gamma^{os}_{b\bar{b}X}$, namely via 
$
\sum_{n=0}^{\infty} \big(m_p - \overline{m} \big)^n\, \frac{1}{n!}\, \frac{\mathrm{d}^n\, \Gamma^{os}_{b\bar{b}X}(m_p ) }{\mathrm{d}\, m_p ^n }\big|_{m_p \rightarrow \overline{m}} 
$, 
is clear based on the comments below ~\eqref{eq:propshift}.
In case one proceeds via the defining form based directly on $S(m_B = Z_{\overline{m}}\, \overline{m})$, e.g.~\eqref{eq:perturbativeRWbare}, then one-particle-reducible (1PR) diagrams with self-energy corrections on external legs shall be included consistently, i.e.~on-shell amputated diagrams alone are no longer enough. 
These 1PR diagrams contain \textit{coincident cut propagators} with the same OPS momentum $p^2 = \overline{m}^2\, \neq m_p^2$ (but with different Feynman $i\varepsilon$ prescriptions) leading to integrals with multiple on-shell poles at the integrand level. 
Although not transparent at first sight,~\eqref{eq:RWdirectequivalence} ensures that eventually exactly the same \textit{identical} fixed-order expression for $\overline{\Gamma}_{b\bar{b}X}$ shall be obtained. 
However, carrying out such an explicit perturbative calculation and validation of this equivalence requires a clear-cut technical prescription of how to deal with the aforementioned integration of coincident cut propagators with the same OPS momentum with possibly different Feynman $i\varepsilon$ prescriptions.
This is the focus of the following subsection.

\subsection{Coincident cut propagators and cancellation of power-like divergences}
\label{subsec:CCP}

In the modulus squared of 1PR diagrams with self-energy corrections to external legs included consistently, there appear coincident cut propagators (CCP) with the same OPS momentum $p^2 = m_R^2\, \neq m_p^2$ but with possibly different Feynman $i\varepsilon$ prescriptions of the following prototype:
\begin{equation}\label{eq:CCPprototype}
\Big(\frac{1}{p^2 - m_R^2 + i \varepsilon} \Big)^{N_L}\, 
\Big[\frac{1}{p^2 - m_R^2 + i \varepsilon} \Big]_{cut}\, 
\Big(\frac{1}{p^2 - m_R^2 - i \varepsilon} \Big)^{N_R} \Big|_{\varepsilon \rightarrow 0^+}  
\end{equation}
with integers $N_{L/R} = 0,\,1,\, 2,\, \cdots$ giving the number of propagators with OPS momentum $p^2 = m_R^2\, \neq m_p^2$ to the left/right of the final-state $cut$, $N  = N_L + N_R + 1$.
It is technically non-trivial to deal with~\eqref{eq:CCPprototype} in practical high-order perturbative calculations.
There are no public IBP reduction tools known to the authors that allow distinction of these momentum-degenerate Feynman propagators with different $i\varepsilon$. 
We checked that a naive treatment by replacing the CCP in~\eqref{eq:CCPprototype} by $\frac{1}{(p^2 - m_R^2 + i 0^{+})^N} \big|_{cut}$ clearly leads to wrong results.

This failure may be appreciated by explicitly rewriting~\eqref{eq:CCPprototype} using the well-known regularized form of $\delta_{\varepsilon}$-function (see,~e.g.~refs.~\cite{Nakanishi:1971GraphTheory,Niemi:1983ea,Landsman:1986uw}) 
\begin{equation}\label{eq:Ddeltadef}
\delta_{\varepsilon}(x) \equiv \frac{\varepsilon}{\pi(x^2+\varepsilon^2)} =\frac{1}{2\pi\mathrm{i}}
  \left[\frac{1}{x-\mathrm{i}\varepsilon}
       -\frac{1}{x+\mathrm{i}\varepsilon}\right]\,,  
\quad 
\frac{\delta_{\varepsilon}(x)}{x + i \varepsilon}
  =-\frac{1}{2}\,\delta_{\varepsilon}'(x)
   - i \pi\,\delta^2_{\varepsilon}(x),
\end{equation}
where $\delta_{\varepsilon}'(x)$ denotes the derivative of $\delta_{\varepsilon}(x)$. 
This also reveals a further issue in~\eqref{eq:CCPprototype}:
it contains actually powers of the $\delta_{\varepsilon}$-function, namely $\delta^N_{\varepsilon}(x)$ with $N>1$, which are ill-defined, i.e.~have no distributional limit as $\varepsilon\to0^+$, under a single one-fold integration $\mathrm{d}\,x$.

Fortunately,~\eqref{eq:CCPprototype} from one specific modulus squared or interference of 1PR diagrams does not appear just on its own in the complete set of the modulus square of 1PR diagrams contributing to the observable, such as $\overline{\Gamma}_{b\bar{b}X}$, at the fixed perturbative order.
We notice that under the condition of \textit{real-valued} self-energy corrections to the external quark lines, which is clearly satisfied by the QCD corrections with stable external quarks in question, all CCPs involved at a fixed perturbative order can be organized into the following sum for which a simple reduction formula can be derived: 
\begin{align} \label{eq:coospropagators}
&\sum_{N_L=0}^{N-1}
\Big(\frac{1}{p^2 - m_R^2 + i \varepsilon} \Big)^{N_L}\, \mathrm{Im}\Big[\frac{1}{p^2 - m_R^2 + i \varepsilon} \Big] \, \Big(\frac{1}{p^2 - m_R^2 - i \varepsilon} \Big)^{N-1-N_L} \Big|_{\varepsilon \rightarrow 0^+}  \,\nonumber\\
& = \mathrm{Im}\Big[\Big(\frac{1}{p^2 - m_R^2 + i \varepsilon} \Big)^N \Big] \Big|_{\varepsilon \rightarrow 0^+}  
= \frac{-\pi}{(N-1)!}\, \frac{\mathrm{d}\,^{N-1}}{\mathrm{d}\,x^{N-1}}\, \delta(p^2-x)  \Big|_{x=m_R^2}\,.    
\end{align}  
Eq.~\eqref{eq:coospropagators} resembles the Cutkosky cutting rule~\cite{Cutkosky:1960sp}, or the 't~Hooft--Veltman covariant cutting rule~\cite{tHooft:1973wag}, except for having all propagators sharing the very same momentum and mass and being a formal identity among the distributions at the integrand level.
The formula~\eqref{eq:coospropagators} can be derived with the help of the following algebraic identity, together with the representation~\eqref{eq:Ddeltadef}: 
for any complex (commuting) quantities $a, b$ and integer $n \geq 0$, 
\begin{equation}
 (b-a)\sum_{i=0}^n a^i b^{n-i}
 =\sum_{i=0}^n\left(a^i b^{n+1-i}-a^{i+1}b^{n-i}\right)
 =b^{n+1}-a^{n+1}.
 \label{eq:telescoping-product}
\end{equation}
For $0 \leq i < n$, the negative term in the $i$-th polynomial summand cancels the positive term in the $(i+1)$-th summand, leaving the two end monomials in the r.h.s~of \eqref{eq:telescoping-product}. 
Eq.~\eqref{eq:coospropagators} then follows from taking $a=(p^2 - m_R^2 + i \varepsilon)^{-1}$ and $b=(p^2 - m_R^2  - i \varepsilon)^{-1}$. 
Similar related formulae as~\eqref{eq:coospropagators} can also be found in refs.~\cite{Bourjaily:2020wvq,Hannesdottir:2022bmo}.
Now the r.h.s. of~\eqref{eq:coospropagators} is a form that the IBP reducers used in this work, Blade and Kira, can handle without issues. 
~\\

As stated right above~\eqref{eq:coospropagators}, its applicability to the squared 1PR amplitudes of $\HtoBBX$ assumes the self-energy corrections $\Sigma_B(\slashed{p},m_B)$ to the external quark legs are real-valued at OPS supplying a common real factor on both sides of the regulated cut, which can thus be pulled outside the sum in~\eqref{eq:coospropagators}. 
It is then natural to investigate what happens or how~\eqref{eq:coospropagators} may be extended in the presence of non-zero absorptive part of $\Sigma_B(\slashed{p},m_B)$ at OPS momentum $p^2 = m_R^2$.
To this end, let us first introduce some convenient compact notations.

With $(\slashed{p}+m_R)(\slashed{p}-m_R) = (p^2 - m_R^2) \mathbf{1} \equiv  u\,\mathbf{1}$ and in view of the Lorentz form-factor decomposition $\Sigma_B(\slashed{p},m_B)=\slashed{p}\,\Sigma_V(p^2)+m_B\Sigma_S(p^2)$, the l.h.s.~of~\eqref{eq:propshift} can be compactly denoted as 
\begin{equation}\label{eq:Pidef}
\frac{m_B+\Sigma_B(\slashed p,m_B)-m_R}{\slashed p-m_R} \equiv \frac{\Pi(u)}{u}\,.    
\end{equation} 
At OPS $u=0$, $\slashed{p}$ acts as $m_R$ and $\Pi(0) = 2 m_R\,\delta m$ from the r.h.s.~of~\eqref{eq:propshift}. 
The tree-level or free Feynman propagator in~\eqref{eq:dysonseries} then reads $(\slashed{p}+m_R)/u$, 
and incorporating the Feynman $i \varepsilon$-prescription we introduce the following pair of compact propagators and decomposition: 
\begin{equation}\label{eq:opse-kernels}
 \mathrm{G}_{\varepsilon}^{\pm}(u)=\frac{1}{u\pm i\varepsilon}=\pi\, \big(\mathrm{P}_{\varepsilon}(u) \mp i\delta_{\varepsilon}(u) \big), \, ~
 \delta_{\varepsilon}(u)=\frac{\varepsilon}{\pi(u^2+\varepsilon^2)}, \,~
 \mathrm{P}_{\varepsilon}(u)=\frac{u}{\pi(u^2+\varepsilon^2)}\,.
\end{equation}
Let $A(u)$ be the remaining amputated (production) amplitude to which the chains of self-energy corrections to external legs in question are attached.  
In terms of these notations, every single insertion of the factor~\eqref{eq:propshift} from the expansion~\eqref{eq:dysonseries} contributes a Feynman-regularized form of \eqref{eq:Pidef}, 
$\Pi\mathrm{G}_{\varepsilon}^{+}$, on the amplitude side and its complex-conjugate $\Pi^*\mathrm{G}_{\varepsilon}^{-}$ on the conjugate side (the right-hand side of the final-state on-shell cut). 
In a chain of $n$ such insertions, cutting one of the $n+1$ tree-level or free quark propagators leaves
$i+j=n$ uncut insertions on the two sides of the final-state cut, 
with this on-shell cut line contributing $(\mathrm{G}_{\varepsilon}^{-}-\mathrm{G}_{\varepsilon}^{+})/(2\pi i)=\delta_{\varepsilon}$.
Summing this type of cuts for $n$ from zero through integer $K$ insertions gives 
\begin{equation}\label{eq:conjugate-insertion-UnstablePropagators}
\mathcal{S}^{U}_{\varepsilon}(K; u)  
\equiv |A|^2
\Big[
   \delta_{\varepsilon}\!\sum_{i+j\leq K}
       (\Pi\mathrm{G}_{\varepsilon}^{+})^i(\Pi^*\mathrm{G}_{\varepsilon}^{-})^j
\Big]
\end{equation}
where the single factor $\delta_{\varepsilon}$ indicates that only a single tree-level quark propagator with momentum $p^2 = m_R^2$ is cut with the corresponding particle in the external state. 
(At a fixed order in $\alpha_s$ the insertions and $|A|^2$ are expanded consistently to that order.)
Clearly under the condition of real-valued quark self-energy $\Pi^* = \Pi$, the degree-(N-1) part of $\mathcal{S}^{U}_{\varepsilon}(K; u)$ reduces to~\eqref{eq:coospropagators} up to an overall factor.
With a non-vanishing absorptive or imaginary part of $\Pi$, we find that, unfortunately, after inserting \eqref{eq:opse-kernels} the $\mathcal{S}^{U}_{\varepsilon}(K; u)$ starts to feature $\delta^N_{\varepsilon}(x)$ with $N>1$ that are ill-defined(!) as $\varepsilon\to0^+$ under a single one-fold integration $\mathrm{d}\,p^2$. 
This means that, unlike the previous case~\eqref{eq:coospropagators}, summing up just this type of cuts in~\eqref{eq:conjugate-insertion-UnstablePropagators} ---through a single tree-level quark propagator with OPS $p^2 = m_R^2$--- does not lead to a quantity well-defined in the limit $\varepsilon \rightarrow 0^+$, let alone a limit for each individual term.

It should be realized, however, that in the presence of a non-vanishing $\mathrm{Im}(\Pi)$, the above sum of single-tree-propagator cuts in~\eqref{eq:conjugate-insertion-UnstablePropagators} does not yet exhaust all possible contributions allowed at the given perturbative order sharing the same kinematics:  
the additional terms corresponding to cuts through the inserted self-energy --- multiple decay products cut simultaneously --- shall be incorporated consistently as well. 
These distinct new internal cuts through the inside of the inserted self-energy diagrams give $\Pi^*-\Pi=-2i\mathrm{Im}(\Pi)$ with the sum over internal cuts~\cite{Denner:2014zga}. 
Cutting one of these $n$ self-energies leaves $i+j=n-1$ un-cut ones distributed between the two sides of the final-state cut, accompanied by all $n+1$ un-cut $\mathrm{G}_{\varepsilon}^{\pm}$.
Summing this type of cuts for $n$ from 1 through integer $K$ insertions gives us 
\begin{equation}\label{eq:conjugate-insertion-StableDecayProds}
\mathcal{S}^D_{\varepsilon}(K; u) 
= |A|^2
\Big[-\frac{\mathrm{Im}(\Pi)}{\pi}\,\mathrm{G}_{\varepsilon}^{+}\mathrm{G}_{\varepsilon}^{-}
     \!\sum_{i+j\leq K-1}(\Pi\mathrm{G}_{\varepsilon}^{+})^i(\Pi^*\mathrm{G}_{\varepsilon}^{-})^j
\Big].
\end{equation}
Now adding up \eqref{eq:conjugate-insertion-UnstablePropagators} and \eqref{eq:conjugate-insertion-StableDecayProds} gives the total 
\begin{align}\label{eq:conjugate-insertion-definitions-full}
\mathcal{S}^{tot}_{\varepsilon}(K;u) 
&= \mathcal{S}^U_{\varepsilon}(K; u) + \mathcal{S}^D_{\varepsilon}(K; u) \nonumber\\
&= |A|^2
\Big[
   \delta_{\varepsilon}\!\sum_{i+j\leq K}
       (\Pi\mathrm{G}_{\varepsilon}^{+})^i(\Pi^*\mathrm{G}_{\varepsilon}^{-})^j
   -\frac{\mathrm{Im}(\Pi)}{\pi}\,\mathrm{G}_{\varepsilon}^{+}\mathrm{G}_{\varepsilon}^{-}
       \!\sum_{i+j\leq K-1}(\Pi\mathrm{G}_{\varepsilon}^{+})^i(\Pi^*\mathrm{G}_{\varepsilon}^{-})^j
\Big]\,.
\end{align}
At $K=0$ the empty second sum leaves $\mathcal{S}^{tot}_{\varepsilon}(0;u)=|A|^2\delta_{\varepsilon}$. 

At fixed insertion degree $n$, the complete cut sum in~\eqref{eq:conjugate-insertion-definitions-full}, with $|A|^2/(2\pi i)$ factored out, equals the difference of the following two uncut chains,
\begin{equation}\label{eq:opse-telescoping-degree}
 \begin{aligned}
 &(\mathrm{G}_{\varepsilon}^{-}-\mathrm{G}_{\varepsilon}^{+})\sum_{i+j=n}
       (\Pi\mathrm{G}_{\varepsilon}^{+})^i(\Pi^*\mathrm{G}_{\varepsilon}^{-})^j
   +(\Pi^*-\Pi)\mathrm{G}_{\varepsilon}^{+}\mathrm{G}_{\varepsilon}^{-}
       \sum_{i+j=n-1}(\Pi\mathrm{G}_{\varepsilon}^{+})^i(\Pi^*\mathrm{G}_{\varepsilon}^{-})^j\\
 &\qquad=\mathrm{G}_{\varepsilon}^{-}(\Pi^*\mathrm{G}_{\varepsilon}^{-})^n
          -\mathrm{G}_{\varepsilon}^{+}(\Pi\mathrm{G}_{\varepsilon}^{+})^n .
 \end{aligned}
\end{equation}
The validity of~\eqref{eq:opse-telescoping-degree} can be demonstrated again with~\eqref{eq:telescoping-product}, by making the identification $a \rightarrow \Pi\mathrm{G}_{\varepsilon}^{+}\,,\, b \rightarrow \Pi^*\mathrm{G}_{\varepsilon}^{-}$.  
Multiplying~\eqref{eq:opse-telescoping-degree} by $\Pi$ pairs the extra $\Pi\mathrm{G}_{\varepsilon}^{+}a^n=a^{n+1}$; the conjugate one requires $\Pi^*$ in place of $\Pi$, so add $(\Pi^*-\Pi)\mathrm{G}_{\varepsilon}^{-}\, b^n$ to both sides; 
consequently, the l.h.s.~and r.h.s.~of~\eqref{eq:opse-telescoping-degree} are transformed respectively to the two sides of the following equation: 
$$
 \underbrace{\big[\Pi(\mathrm{G}_{\varepsilon}^{-}-\mathrm{G}_{\varepsilon}^{+})
        +(\Pi^*-\Pi)\mathrm{G}_{\varepsilon}^{-}\big]}_{b-a}
       \sum_{i+j=n}a^i b^j
 =\underbrace{\Pi(\mathrm{G}_{\varepsilon}^{-}b^n-\mathrm{G}_{\varepsilon}^{+}a^n)
        +(\Pi^*-\Pi)\mathrm{G}_{\varepsilon}^{-}b^n}_{b^{n+1}-a^{n+1}} ,
$$
whose validity becomes transparent given~\eqref{eq:telescoping-product}.

The r.h.s.~expression of \eqref{eq:opse-telescoping-degree} is essentially the difference between the conjugate of $\Pi^n(\mathrm{G}_{\varepsilon}^{+})^{n+1}$ and the expression itself, namely $-2i\mathrm{Im}[\Pi^n(\mathrm{G}_{\varepsilon}^{+})^{n+1}]$. 
This expression can be further simplified by noting 
\begin{equation}\label{eq:properpower}
(\mathrm{G}_{\varepsilon}^{\pm})^{n+1}=\frac{(-1)^n}{n!} \, \partial_u^n\mathrm{G}_{\varepsilon}^{\pm} = \frac{(-1)^n}{n!} \pi\, (\mathrm{P}_{\varepsilon}^{(n)}\mp i\delta_{\varepsilon}^{(n)})     
\end{equation}
following from repeated differentiation of $\mathrm{G}_{\varepsilon}^{\pm}$ in $u$ using its definition~\eqref{eq:opse-kernels}. 
The superscript $(n)$ differentiates only the $\delta_{\varepsilon}$ and $\mathrm{P}_{\varepsilon}$ functions in $u$ at fixed $\varepsilon$, and they shall be distinguished from the powers such as $\delta^n_{\varepsilon}(x)$ that are ill-defined as $\varepsilon\to0^+$ under a single one-fold integration $\mathrm{d}\,x$ for $n>1$. 
Now combining \eqref{eq:conjugate-insertion-definitions-full}, ~\eqref{eq:opse-telescoping-degree} and \eqref{eq:properpower}, we finally obtain the following result for $\mathcal{S}^{tot}_{\varepsilon}(K;u)$: 
\begin{align} \label{eq:conjugate-triangular-exact-full-compact}
\mathcal{S}^{tot}_{\varepsilon}(K;u)
 &=\frac{|A|^2}{2\pi i}\sum_{n=0}^K
       \big[(\Pi^*)^n(\mathrm{G}_{\varepsilon}^{-})^{n+1}-\Pi^n(\mathrm{G}_{\varepsilon}^{+})^{n+1}\big]\nonumber\\
 &=|A|^2\sum\nolimits_{n=0}^K\frac{(-1)^n}{n!}
    \left[\frac{\Pi^n+(\Pi^*)^n}{2}\,\delta_{\varepsilon}^{(n)}
         -\frac{\Pi^n-(\Pi^*)^n}{2i}\,\mathrm{P}_{\varepsilon}^{(n)}\right]\nonumber\\  
 &=\boxed{ |A|^2\sum_{n=0}^K\frac{(-1)^n}{n!}
    \big[\mathrm{Re}(\Pi^n)\delta_{\varepsilon}^{(n)}
    -\mathrm{Im}(\Pi^n)\mathrm{P}_{\varepsilon}^{(n)}\big] }
\end{align}
where the $\mathrm{Re}/\mathrm{Im}$ acts on $\Pi^n$.
This final explicit form holds point-wise for finite $A(u), \Pi(u)$ at $\varepsilon > 0$. 
The most important feature is that \textit{only} after adding up \eqref{eq:conjugate-insertion-UnstablePropagators} and \eqref{eq:conjugate-insertion-StableDecayProds}, do we then observe the cancellation of the ill-defined (in the limit $\varepsilon \rightarrow 0$) powers such as $\delta^n_{\varepsilon}(x)$ with $n>1$ in \eqref{eq:conjugate-triangular-exact-full-compact}, which holds at each individual insertion degree $n$ without resummation to all orders. 
The remaining derivatives of the $\delta_{\varepsilon}$ and $\mathrm{P}_{\varepsilon}$ functions in $u$ at fixed $\varepsilon$ are defined through integration by parts when the integration of the product with some regular test functions is considered.\footnote{For example, with a test function $f(u)$ regular at $u=0$, we have $\int\!\mathrm du\, (-1)^n \delta^{(n)}(u)\, f(u) = \left.\frac{\mathrm d^n}{\mathrm du^n} f(u) \right|_{u=0}$.}

We note in passing that the explicit result for the special case of $n=1$ in \eqref{eq:conjugate-triangular-exact-full-compact}, namely $ \delta_{\varepsilon}(\Pi\mathrm{G}_{\varepsilon}^{+}+\Pi^*\mathrm{G}_{\varepsilon}^{-}) -  \mathrm{G}_{\varepsilon}^{+} \mathrm{G}_{\varepsilon}^{-} \, \mathrm{Im}(\Pi) /\pi\, = -\mathrm{Re}(\Pi)\,\delta_{\varepsilon}'+\mathrm{Im}(\Pi)\,\mathrm{P}_{\varepsilon}' $
was worked out in ref.~\cite{Matak:2022qwc} in the context of scalar resonance production explicitly at next-to-leading order via employing the derivative properties of $\delta_{\varepsilon}$ and $\mathrm{P}_{\varepsilon}$ functions as \textit{distributions}. 
For real-valued $\Pi(u)$ in the integration region, $\mathrm{Im}(\Pi)$-dependent terms vanish, hence the absence of $\mathcal{S}^D_{\varepsilon}(K; u)$ in \eqref{eq:conjugate-insertion-StableDecayProds}, and \eqref{eq:conjugate-triangular-exact-full-compact} reduces essentially back to our earlier simpler case~\eqref{eq:coospropagators} apart from the overall multiplicative weight $|A|^2\, \Pi^n$.
~\\

Although the remaining derivatives of the $\delta_{\varepsilon}$ (and $\mathrm{P}_{\varepsilon}$) in \eqref{eq:conjugate-triangular-exact-full-compact} are well-defined  and can be calculated in the limit of $\varepsilon \rightarrow 0$, there are also practical consequences in fixed-order perturbative calculations calling for extra attention.   
Consider now the integration of \eqref{eq:conjugate-triangular-exact-full-compact} with measure $\int \mathrm{d}u \, \rho$ with the (smooth) weight $\rho$ containing phase-space Jacobian and possible constraints defining the region in question. 
Let $F(u) = |A|^2 \rho$, which depends on $u$ and $m_R$ among other independent kinematics and/or parameters fixed and suppressed for simplicity. 
Then the term of insertion-degree $n$ in  this integral reads 
\begin{align}  \label{eq:cutdelta-complex-action} 
 \frac{(-1)^n}{n!}\int\!\mathrm du\, F\, 
  \big[\mathrm{Re}(\Pi^n)\, \delta_{\varepsilon}^{(n)}
          -\mathrm{Im}(\Pi^n) \, \mathrm{P}_{\varepsilon}^{(n)}\big] 
 \,=\, 
 \frac1{n!}\int\!\mathrm du\,\big\{
   \delta_{\varepsilon}\, \partial_u^n [F\, \mathrm{Re}(\Pi^n)]
   -\mathrm{P}_{\varepsilon} \, \partial_u^n [F\, \mathrm{Im}(\Pi^n)]\big\} 
\end{align}
where integration-by-parts is applied repeatedly to rewrite the original derivatives of $\delta_{\varepsilon}$ (and $\mathrm{P}_{\varepsilon}$) \textit{assuming} vanishing integration of the total-derivative terms and the existence of the derivatives of $F$ in the domain in question. 
Under such a regularity condition, \eqref{eq:cutdelta-complex-action} may be further reduced into the following form in the limit $\varepsilon \rightarrow 0$: 
$$
\frac{1}{n!}\Big(
\partial_u^n[F\, \mathrm{Re}(\Pi^n)]\big|_{u \rightarrow 0}
-\frac{1}{\pi}\mathrm{PV}\Big[ \int \frac{\mathrm du}{u}\, \partial_u^n[F\, \mathrm{Im}(\Pi^n)] \Big]
\Big)
$$
where the first term extracts the derivatives of the whole product $F\, \mathrm{Re}(\Pi^n)$ at the OPS point $u=0$, i.e.~$p^2=m_R^2$, and the second term is the Cauchy principal value of the continuum integral.\footnote{For example, with a regular test function $f(u)$, we have $\int_{-\infty}^{+\infty} \mathrm{P}_{\varepsilon}(u)\, f(u)\,\mathrm du
= \frac1\pi\int_0^{+\infty} \frac{f(u)-f(-u)}{u}\,
\frac{u^2}{u^2+\varepsilon^2}\,\mathrm du$ which reduces to 
$\frac1\pi\int_{0^+}^{+\infty} \frac{f(u)-f(-u)}{u}\,\mathrm du$ in the limit $\varepsilon \to 0^+$.}  
(If the aforementioned regularity condition is not satisfied by the integrand in question, additional regulators may be needed.) 
~\\

For real-valued self-energy $\Pi$ in $\HtoBBX$ considered here, \eqref{eq:cutdelta-complex-action} can be further simplified to $\frac{1}{n!}\partial_u^n[\Pi^n F] \big|_{u \rightarrow 0}$.
In view of the perturbative transformation formula~\eqref{eq:perturbativeRW} or ~\eqref{eq:RWdirectequivalence} to derive the fixed-order $\overline{\Gamma}_{b\bar{b}X}$, these derivatives at $u=0$, i.e.~$p^2$ evaluated at $m_R^2$, account for the contributions due to the implicit $m_R$ dependence induced via the on-shell kinematic constraint $p^2 = m_R^2$. 
Expanding $\partial_u^n[\Pi^n F] \big|_{u \rightarrow 0}$ thus shows clearly that for $\HtoBBX$ computed with a non-pole $b$-quark mass, such as $\MSbar$ mass, both the derivatives of the squared amputated production amplitudes (via $F$) and those of the self-energy corrections to the external legs (via $\Pi$ or $\Sigma$) are involved in $\overline{\Gamma}_{b\bar{b}X}$.

With the off-shell regularization $u = p^2 - m_R^2$, it is straightforward to demonstrate, using the one-loop expressions, that $\partial^n_u\, \Pi$ or $\partial^n_{p^2}\, \Sigma$ exhibits an inverse power-singular behavior in the small off-shellness, proportional to $(-u-i0)^{d-3-n}=(-u-i0)^{1-2\epsilon-n}$ in the limit $u \rightarrow 0$.
It is very instructive to demonstrate that the same physical point can also be seen using the dimensional regularization with spacetime-dimension $d = 4 - 2 \epsilon$.
Following from the Feynman diagrammatic representation, the derivatives of the one-loop bare self-energy $\Sigma_B$ evaluated right at OPS $p^2 = m_R^2$, including $\Sigma_B$ itself, admit the following generic parameterization 
\begin{equation}\label{eq:deriSE}
\frac{\partial^n}{\partial u^n}\, \Sigma_B \big|_{u =0}  = \sum_{\alpha,\beta}\, \mathrm{c}_{\alpha,\beta}(d)  \,  B(d,\alpha,\beta; p^2=m_R^2)     
\end{equation}
where the linear coefficients $\mathrm{c}_{\alpha,\beta}(d)$ of the one-loop on-shell bubble integrals $B(d,\alpha,\beta; p^2=m_R^2)$, defined in~\eqref{eq:OnShellBubble}, are some simple polynomial in $d$, and $\beta$ ranges from 1 to a maximum integer set by the order of derivatives plus 1 (while $\alpha$ ranges from 0 up to a value less than the order of derivatives).
No IBP reduction shall be applied to \eqref{eq:deriSE} here, to keep the ultraviolet and/or infrared origins of the poles in $\epsilon$ apparent. 
The closed-form of $B(d,\alpha,\beta; p^2=m_R^2)$ reads 
\begin{align}
\begin{split} \label{eq:OnShellBubble}
B(d,\alpha,\beta; p^2=m_R^2)  
&\equiv  \int \frac{\mathrm{d}^d l}{i \pi^{d/2}} \frac{1}{\big(-l^2-i0^+\big)^\alpha\big(-(l+p)^2+m_R^2-i0^+\big)^\beta} \; \Big|_{p^2 = m_R^2} \\
&= \frac{\Gamma(\alpha+\beta-d/2)}{\Gamma(\beta)} \frac{\Gamma(d-2\alpha-\beta)}{\Gamma(d-\alpha-\beta)} \frac{1}{\big( m_R^2 \big)^{\alpha+\beta-d/2}} \; .
\end{split}      
\end{align} 
Possible divergences in $B(d,\alpha,\beta; p^2=m_R^2)$ of ultraviolet origin are known to be regularized as poles located on the positive real-$d$-axis, namely those of $\Gamma(\alpha+\beta-d/2)$ at $\alpha+\beta - d/2 = 0,-1,-2,\dots$ (with positive $\alpha\,,\beta$). 
However, it also exhibits potential infrared singularities from some positive point (for positive $\alpha\,,\beta$) extended to the negative real-$d$-axis, namely poles of $\Gamma(d-2\alpha-\beta)$ at $d-2\alpha-\beta = 0,-1,-2,\dots$, 
due to the behaviour of the integrand at $l = 0$. 
We thus observe that the highest positioned poles of infrared origin in the $n$-th momentum/mass-derivative~\eqref{eq:deriSE} of $\Sigma_B$ are those of $\Gamma(d - 3 - n)$.
This dimensionally regulated pole is interpreted as a logarithmic infrared divergence in spacetime-dimension $d = 3 + n$ and for $n > 1$ corresponds to a power-like infrared divergence in 4 dimensions.

On the other hand, in spite of the appearance of power-like infrared singularities in these intermediate high-order derivatives of self-energies at OPS with a non-pole mass, we have obtained a well-behaved finite result for $\overline{\Gamma}_{b\bar{b}X}$ by the direct computation as described in subsection~\ref{subsec:CCP} that agrees \textit{exactly} with the expression derived from the OMS result $\Gamma^{os}_{b\bar{b}X}(m_p)$ using~\eqref{eq:perturbativeRW}, namely  
$
\sum_{n=0}^{\infty} \big(m_p - \overline{m} \big)^n\, \frac{1}{n!}\, \frac{\mathrm{d}^n\, \Gamma^{os}_{b\bar{b}X}(m_p) }{\mathrm{d}\, m_p ^n }\big|_{m_p \rightarrow \overline{m}} 
$.
We thus conclude that intermediate power-like IR divergences generated in derivatives of self-energies~\eqref{eq:deriSE} must cancel in the complete inclusive width. Cancellations against derivatives of the squared amputated production amplitudes may occur in the combinations where both appear, e.g.~in $\frac{1}{n!}\partial_u^n[\Pi^n F] \big|_{u \rightarrow 0}$ or more generally \eqref{eq:cutdelta-complex-action}.

It might be interesting to compare the appearance of power divergences of IR nature in the individual contributing pieces discussed above with those analyzed in ref.~\cite{Passera:1998uj,Kniehl:2001ch} which were viewed as intrinsic defects of the real-valued `on-shell' mass schemes for unstable charged particles in gauge theories. 
The technical mechanism behind their generation is very similar, except that the mass shift $\delta m_R = m_p-m_R$ from a pole-mass to a non-pole mass is real-valued in the above analysis, rather than having an imaginary component. 
We thus believe that useful insight may be drawn out of the above demonstration regarding the treatment of unstable particles, in particular the choice of renormalized masses.   
For example, the similar intermediate power-like IR divergences generated in individual pieces in the direct computation of $\overline{\Gamma}_{b\bar{b}X}$ with $\MSbar$-mass shall not be a show-stopper for defining and consistently computing physical observables directly in terms of a non-pole mass renormalization scheme without any explicit reference to the (complex) pole mass both conceptually and technically from the outset.

\section{Conclusion}
\label{sec:conc}

In this work the QCD corrections to $\HtoBBX$ with finite $b$-quark-mass effects in the heavy-top Higgs effective field theory, up to four loops with cuts, are completed which cover the perturbative corrections through $\mathcal{O}(\alpha_s^3)$ for the $y_b^2$-contribution, $\mathcal{O}(\alpha_s^4)$ for the $y_b\,y_t$-contribution, and $\mathcal{O}(\alpha_s^5)$ for the $y_t^2$-contribution. 
With the practically complete $\mathcal{O}(\alpha_s^4)$ corrections included, we obtain $\overline{\Gamma}_{b\bar{b}X}(\mu=m_h) = 2.4326(60) ~\text{MeV}\,$ 
where the QCD scale uncertainty is reduced to about $\pm 0.25\%$, comparable to the projected experimental precision on the $b\bar b$ signal rate at future lepton colliders.

The leading $b$-mass-suppressed double-logarithmic corrections in the $y_b\,y_t$-part, including both virtual and real-radiation corrections, are extracted, and we find that at the next-to-next-to-leading order examined here only the Abelian components remain the same as predicted by the known factorization formula for the IR-subtracted on-shell Higgs-gluon form factor. 
Using the low-energy Higgs theorem and a peculiar \textit{invariance} property we noted for this class of terms, we propose a conjecture for the all-order structure of the leading quark-mass-suppressed double-logarithmic QCD corrections to $gg \rightarrow Z^{*}H$ with an off-shell Z-boson and (soft) Higgs in the high energy limit. 
Extrapolation to the less exceptional kinematic configuration with a hard-recoiling Higgs boson or a physical on-shell Z-boson is not established, and hence the extension to the usual $\ggZH$ process also remains conjectural. 
The novel insight revealed in our approach may be useful beyond this particular process considered here.

We have demonstrated how to compute $\overline{\Gamma}_{b\bar{b}X}$ \textit{directly} through squared amplitudes defined with a non-pole $\MSbar$ mass from the outset and treat accordingly the coincident cut propagators sharing the same \textit{on-propagator-mass-shell} momentum but different Feynman-$i\varepsilon$ prescriptions, with interesting technical subtleties revealed firstly in this context. 
These non-trivial implications concern the systematic order-by-order cancellation of intermediate infrared power divergences generated in multiple derivatives of self-energy functions and the cancellation of the ill-defined distribution terms (in the presence of absorptive parts in the self-energy functions) when a non-pole mass, e.g.~$\MSbar$-mass or $\sigma$-mass, is employed throughout. 
Based on the analysis carried out in this work, we see no obstacle in principle to defining and consistently computing physical observables directly in terms of a non-pole mass renormalization scheme in general, without any explicit reference to the (complex) pole mass both conceptually and technically.

\section*{Acknowledgments}
We would like to thank Tao Liu for helpful communication, especially regarding ref.~\cite{Liu:2017vkm}, and also Zhe Li and Hong-Yang Han.
The work of L.~C. was supported by the Natural Science Foundation of China under contract No.~12675122, No.~12321005 and in part by grants from the Department of Science and Technology of Shandong province tsqn202312052 and 2024HWYQ-005.
The work of M.~N. was supported by the European Research Council (ERC) under the European Union's Horizon 2020 research and innovation program grant agreement 101019620 (ERC Advanced Grant TOPUP).
The work of X.~G. was supported by the United States Department of Energy under Contract DE-AC02-76SF00515.
The work of X.~C. was supported by the Swiss National Science Foundation (SNSF) under contract 200020$\_$219367 and partly by the UZH Postdoc Grant No.~[FK-25-104].

\bibliography{H2bbX4LinHEFT_masslogs} 
\bibliographystyle{utphysM}
\end{document}